\documentclass{article}

\usepackage{arxiv}

\usepackage[utf8]{inputenc} 
\usepackage[T1]{fontenc}    
\usepackage{hyperref}       
\usepackage{url}            
\usepackage{booktabs}       
\usepackage{amsfonts}       
\usepackage{nicefrac}       
\usepackage{microtype}      
\usepackage{lipsum}		
\usepackage{graphicx}
\usepackage{natbib}
\usepackage{doi}
\usepackage[toc,page,title,titletoc]{appendix}
\usepackage{booktabs}
\usepackage{siunitx}
\graphicspath{{Fig/}}
\usepackage{bm}
\usepackage{amsmath}
\usepackage{booktabs}
\usepackage{threeparttable}
\usepackage{float}
\usepackage{caption}
\usepackage{tabularx}
\usepackage{multirow}
\usepackage{wrapfig}

\title{No Single Lens on Uncertainty: \\ How Decision-Makers Vary in Their Use of Uncertainty in Environmental Maps}

\author{ \href{https://orcid.org/0000-0001-9070-0091}{\includegraphics[scale=0.06]{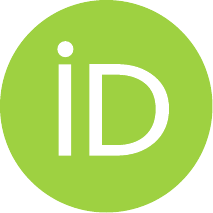}\hspace{1mm}Petra Kuhnert}\thanks{Corresponding author. \href{email:petra.kuhnert@csiro.au}{petra.kuhnert@csiro.au}} \\
	CSIRO\\
	41 Boggo Road,\\
	Dutton Park, QLD 4102 Australia\\ 
	\texttt{petra.kuhnert@csiro.au} \\
    \And
    \href{https://orcid.org/0000-0002-2427-8440}{\includegraphics[scale=0.06]{orcid.pdf}\hspace{1mm}Sarah Hartman} \\
	CSIRO\\
	41 Boggo Road,\\
	Dutton Park, QLD 4102 Australia\\ 
	\texttt{sarah.hartman@csiro.au} \\
	\And
    \href{https://orcid.org/0000-0002-0337-0395}{\includegraphics[scale=0.06]{orcid.pdf}\hspace{1mm}Sevvandi Kandanaarachchi} \\
	CSIRO\\
	Research Way,\\
	Clayton, VIC 3168 Australia\\ 
	\texttt{sevvandi.kandanaarachchi@csiro.au} \\
	\And
    \href{https://orcid.org/0009-0000-4500-5006}{\includegraphics[scale=0.06]{orcid.pdf}\hspace{1mm}Brodie Oldfield} \\
	CSIRO\\
	26 Pembroke Road, \\
	Marsfield, NSW 2122 Australia\\ 
	\texttt{brodie.oldfield@csiro.au} \\
	\And
	\href{https://orcid.org/0000-0003-3029-2799}{\includegraphics[scale=0.06]{orcid.pdf}\hspace{1mm}Lane Harrison} \\
	Department of Computer Science\\
	Worcester Polytechnic Institute, \\
    100 Institute Road, Worcester 01609 USA \\
	\texttt{ltharrison@wpi.edu} \\
    \And
	\href{https://orcid.org/0000-0002-7855-1123}{\includegraphics[scale=0.06]{orcid.pdf}\hspace{1mm}Carolyn Huston} \\
	CSIRO\\
	Research Way,\\
	Clayton, VIC 3168 Australia\\ 
	\texttt{carolyn.huston@csiro.au} \\	
}

\renewcommand{\shorttitle}{No Single Lens on Uncertainty}

\begin{document}
\maketitle

\begin{abstract}
	Despite growing emphasis on uncertainty quantification for risk-based decision-making, the practical value of communicating uncertainty through visualisation in spatial applications remains underexplored. While many uncertainty visualisation methods have been proposed, it is unclear how effective these visualisations are in professional practice and sense-making, where material must be interpreted, judged and acted upon. Using an environmental case study of sediment pollutants in the Great Barrier Reef (GBR), we examined expert decision-making using conventional (univariate) and uncertainty-aware (bivariate) maps generated with the R package \texttt{Vizumap}. Thirty-nine participants from diverse professional roles provided perspectives on how uncertainty information is incorporated into decision-making. Quantitative and qualitative responses were analysed using statistical and content analysis methods, respectively. Results revealed that visualisation preferences varied among respondents, with just over half (54\%) reporting that uncertainty information was useful for decision-making. Qualitative responses highlighted that cognitive load, decision context, and familiarity with statistical concepts impacted decision-making. Preferences also shifted in some instances where map patterns were more variable, suggesting that both the characteristics of the visualisation and domain knowledge can influence decision-making. Overall, the findings indicate that uncertainty visualisations are not interpreted uniformly and that accounting for multiple user perspectives during visualisation design may support more informed decision-making.
\end{abstract}

\keywords{bivariate maps \and Great Barrier Reef (GBR) \and environmental decision-making \and pollutants \and spatial uncertainty \and uncertainty visualisation \and Vizumap}

\section{Introduction} \label{sec:intro}
Measures of uncertainty are a fundamental component of a statistical analysis and, given the statistical foundations underlying many Artificial Intelligence (AI) methods \citep{rss2026}, uncertainty should be considered an integral component of AI models.  Irrespective of the modelling framework used, uncertainty helps characterise the accuracy of estimates and identify where data, knowledge, or understanding are limited. Beyond providing insight into predictive capability, uncertainty is interpreted and negotiated by users, creating an ``opportunity for learning and change" \citep{Spiegelhalter2024}. Consequently, the challenge extends beyond quantifying uncertainty to communicating it effectively. This is particularly important in situations of deep uncertainty, where visualisation approaches can play a critical role in supporting understanding and decision-making\citep{Hadjimichael2024}.

Uncertainty quantification has been well researched, with many resources providing approaches to uncertainty quantification with a focus on decision-making \citep{Sain2025, Spiegelhalter2024, Lele2020}. Bayesian statistical methods, in particular, are well suited to accommodate uncertainty due to their hierarchical nature and probabilistic treatment of unknown quantities. As a result, they have been used to solve a wide range of problems across domains \citep{Gladish2016}. For example, the Bayesian Hierarchical Model (BHM) provides an effective framework for integrating process-based models, observational data, prior information, and their associated uncertainties into a unified predictive probability distribution (posterior distribution) that explicitly accounts for uncertainty at each level of the hierarchy \citep{Kuhnert2017, Gelman2013}. These features make Bayesian methods particularly valuable in environmental applications, where observational data may be spatially or temporally incomplete, decision contexts can be misaligned with available data, and complex interactions result in multiple sources of uncertainty.   

Beyond quantifying uncertainty, a key challenge is communicating it in ways that support interpretation and decision-making by end users.  Reviews of uncertainty visualisation have been outlined in \cite{Mason2024} and \cite{Kamal2021}. While \cite{Kamal2021} discusses the concept of uncertainty and its definitions throughout the literature, and examines different types of approaches for visually communicating uncertainty, \cite{Mason2024} explores how a good visualisation can explicitly connect model outcomes to decision-making tasks that are not obscured by the uncertainty itself. \cite{Mason2024} in particular suggest that uncertainty visualisations should focus on suppressing uncertainty rather than highlighting it, as most visualisations either treat uncertainty as a variable or statistic, making its interpretation alongside an estimate difficult to interpret.  

In the context of spatial modelling, uncertainty visualisation on maps has been explored as a means of communicating complex spatial estimates and their associated uncertainty to diverse decision-makers \citep{Lucchesi2017}. To support these efforts, a selection of tools has been developed for uncertainty visualisation \citep{Ma2026, Mason2026, Lucchesi2021}, including Vizumap \citep{Lucchesi2021}. This R package offers four methods for visualising uncertainty in spatial data. Among these, the bivariate map visualises predictions and uncertainties together on a map using a user-selected two-dimensional colour scheme. This approach allows uncertainty to be visualised alongside the prediction, helping decision-makers interpret both pieces of information simultaneously. The use of this approach and its influence on the development of subsequent methods suggest that it is gaining traction as a method for communicating spatial uncertainty on maps \citep{Cameron2026, Wellington2023, Das2022}. This is an important area of uncertainty communication because while decisions are often made with uncertain information, how uncertainty is visualised or otherwise communicated can have an impact on decision making \citep{matzen2024transparent}. Even in domains where geospatial uncertainty is commonly represented, non-experts can misinterpret the underlying distributional meaning of the uncertainty \citep{ruginski2016non}.

Despite advances in uncertainty quantification and its visualisation, however, limited attention has been paid to how uncertainty-aware visualisations like the bivariate map influence expert decision-making. In fact, a recent perspective has highlighted the challenges associated with decision-making under deep uncertainty \citep{Hadjimichael2024}. Environmental decision-making often requires choices to be made using incomplete information, imperfect observations and models with embedded assumptions \citep{Refsgaard_2007}. Risk-based environmental decision-making therefore requires experts to exercise judgement, critically evaluate evidence and interpret model outputs (including uncertainty) alongside domain knowledge. Given the central role of expert interpretation in this process, it is important to understand how uncertainty and its visual representation are incorporated into decision-making. This shift in thinking reframes communication as sociotechnical in nature \citep{delacroix2025}, considering statistical representation alongside professional judgement. 

Against this backdrop, this study examines how visual representations of uncertainty influence expert sense-making in risk-based environmental decision-making. Building on the concepts and development of the Vizumap package \citep{Lucchesi2017, Kuhnert2018, Lucchesi2021}, we conduct an expert user study using a sediment load prediction case study from a subcatchment of the Great Barrier Reef (GBR) \citep{Gladish2016}. We evaluate how visualising uncertainty on a map alongside predictions using the bivariate mapping approach influences the decision-making of end users and which features of the visualisation facilitate or hinder their ability to make decisions. 

The paper is organised as follows: we begin by outlining the case study in Section~\ref{sec:casestudy}. Then, in Section~\ref{sec:methods}, we introduce the design of the user study to elicit both quantitative and qualitative information about how each user made decisions with and without uncertainty. Section~\ref{sec:results} performs an exploratory data analysis of the qualitative responses coupled with a log-linear model to explore how the bivariate map shapes participants' decision-making choices.  Finally, in Section~\ref{sec:discussion}, we end with a discussion on the implications of our findings more broadly, and consider in Section~\ref{sec:conclusion} the sociotechnical considerations of a decision-maker and how uncertainty communication and sense-making in this context can be used to inform decisions moving forward.

\section{Case Study}\label{sec:casestudy}
\subsection{Spatial Distribution of Sediment Runoff from the Upper Burdekin Catchment}\label{subsec:GBRcatchments}

The Great Barrier Reef (GBR) is the world's largest coral reef ecosystem, extending approximately 2,300 kilometres along Australia's eastern coast and covering approximately 344,400 square kilometres \citep{unesco_gbr}. Sediment runoff from GBR catchments, particularly during the wet season, can detrimentally impact marine communities. These impacts can be exacerbated by a range of factors, including natural and anthropogenic drivers such as weather events (i.e., droughts, floods, cyclones) and land management changes, respectively \citep{Fabricius2025, Lewis2021}. A recent long-term investigation of sediment and nutrient concentration trends revealed significant non-linear relationships between the two \citep{James2026}. These trends are likely to reflect the combined influence of multiple factors over time, including management interventions, climate variability, river flow dynamics and catchment land-use change.  For suspended sediment, concentrations in the Burdekin catchment were estimated to have declined by an average of 4.5\% per year over the 28.5-year study period, indicating a positive response that, if sustained, should lead to further reductions in sediment concentrations. 

Detecting trends in highly variable and dynamic river systems is challenging and requires carefully designed monitoring programs to ensure sufficient data are collected for robust trend estimation. As Darnell et al. \citeyearpar{Darnell2012} note, at least 20 years of monitoring data are required to confidently estimate trends in highly variable catchments such as the Burdekin. Uncertainty is central to this process and, in a spatial context, can complicate assessments of monitoring adequacy and sampling effectiveness.  When communicated visually, uncertainty can provide decision-makers with valuable additional context, but its interpretation may also be influenced by how the information is presented and perceived \citep{Kuhnert2018}.

This study focuses on the Upper Burdekin catchment, a subcatchment of the Burdekin catchment in the GBR, where total suspended sediments (TSS) have been monitored over time to assess potential impacts on the marine environment \citep{Bainbridge2014}. We used outputs from a spatio-temporal BHM \citep{Gladish2016}, developed from 20 years of sediment and flow monitoring data and coupled with Source Catchments model outputs \citep{CarrPodger2012} across 411 locations. Using catchment estimates from selected years, we examined how uncertainty can inform decision-making, particularly when visualised alongside model estimates to guide the prioritisation and placement of future sampling effort.

\subsection{Bivariate Visualisation using Vizumap}\label{subsec:vizumapcasestudy}

Bivariate maps were first proposed in 1975 as a way to jointly communicate information from two explanatory variables \citep{Meyer1975}. Their use was limited, with concerns that colour schemes for these bivariate representations appeared arbitrary, and logical ordering of colours on a map would be difficult to convey uncertainty \citep{Lucchesi2017}. Bivariate colour schemes that spanned four or more bins in each direction were not uncommon. Vizumap \citep{Lucchesi2021} was developed to alleviate these issues. In the Vizumap bivariate map, only nine colours are displayed on a 3x3 grid. One axis represents the estimated values, while the other represents the uncertainty. Each cell on the grid represents a combination of the estimate with the uncertainty. Grid colours are generated by blending two colours using either additive or subtractive colour mixing, where subtractive mixing produces the results expected from physical pigments (e.g., blue and yellow produce green). The resulting colours are then assigned to selected bins for each variable and displayed on a spatial map.  Blends of low estimates and low errors appear pale or white in colour, while high estimates and high errors appear darker in colour. The figure's legend is then rotated so the lighter colours appear at the bottom, while darker colours are located at the top, although this could be reversed. Since its publication, variations of this type of visualisation have been explored \citep{Ma2026, Mason2026}.

\section{Methods}\label{sec:methods}

We investigated how experts interpret and respond to uncertainty when making risk-based environmental decisions, using sediment concentrations in the GBR as a motivating case study. Participants completed a decision-making exercise based on conventional (univariate) and uncertainty-aware (bivariate) representations (Section \ref{subsec:surveymeth}). Using statistical (Section \ref{subsec:statanalmeth}) and content analysis (Section \ref{subsec:contentmeth}) methods, we examined how participants interpreted uncertainty and incorporated it into decisions.

\begin{figure}[htpb]
\centering
\begin{tabular}{cc}
\includegraphics[width=0.4\textwidth]{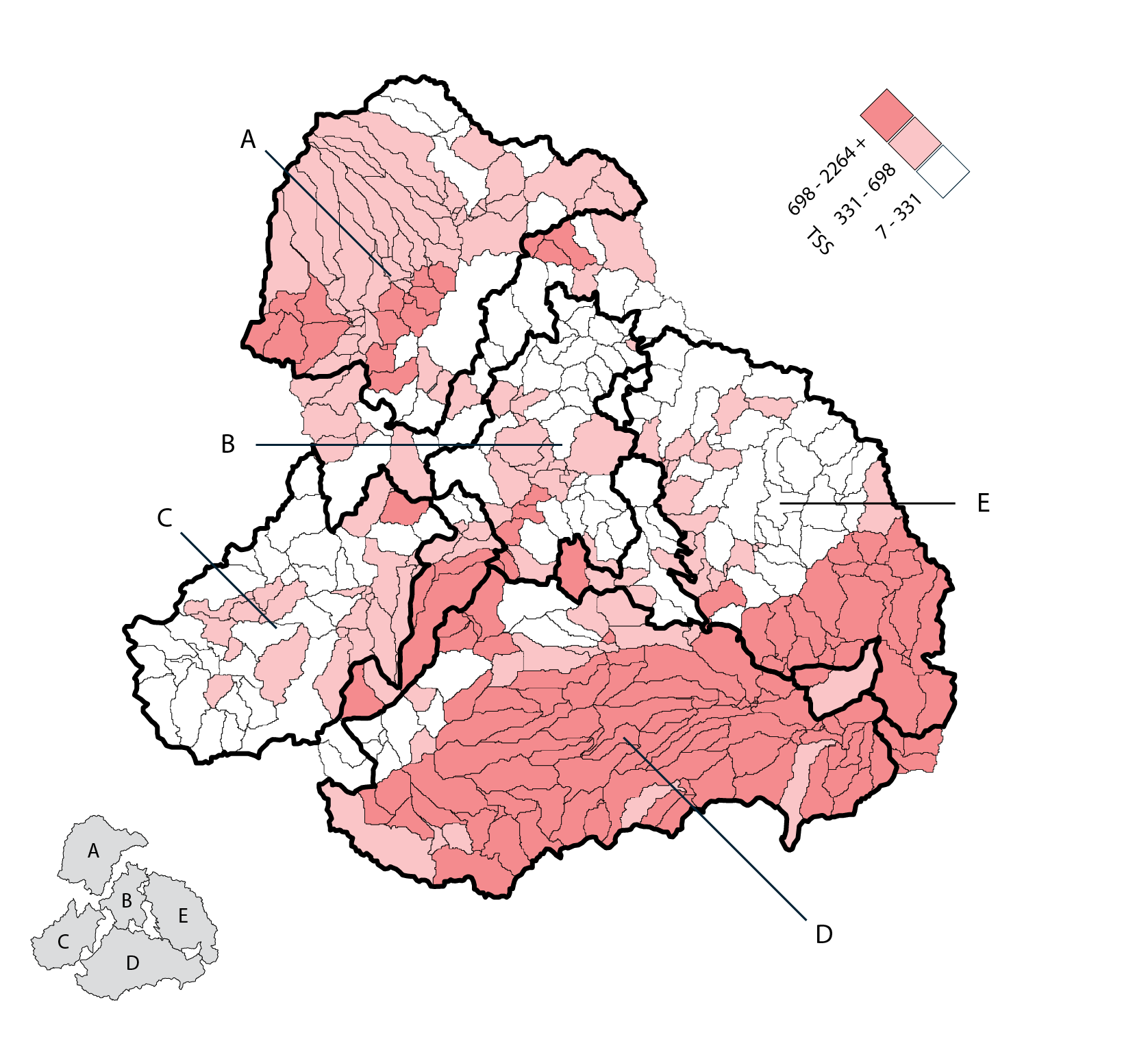} &
\includegraphics[width=0.4\textwidth]{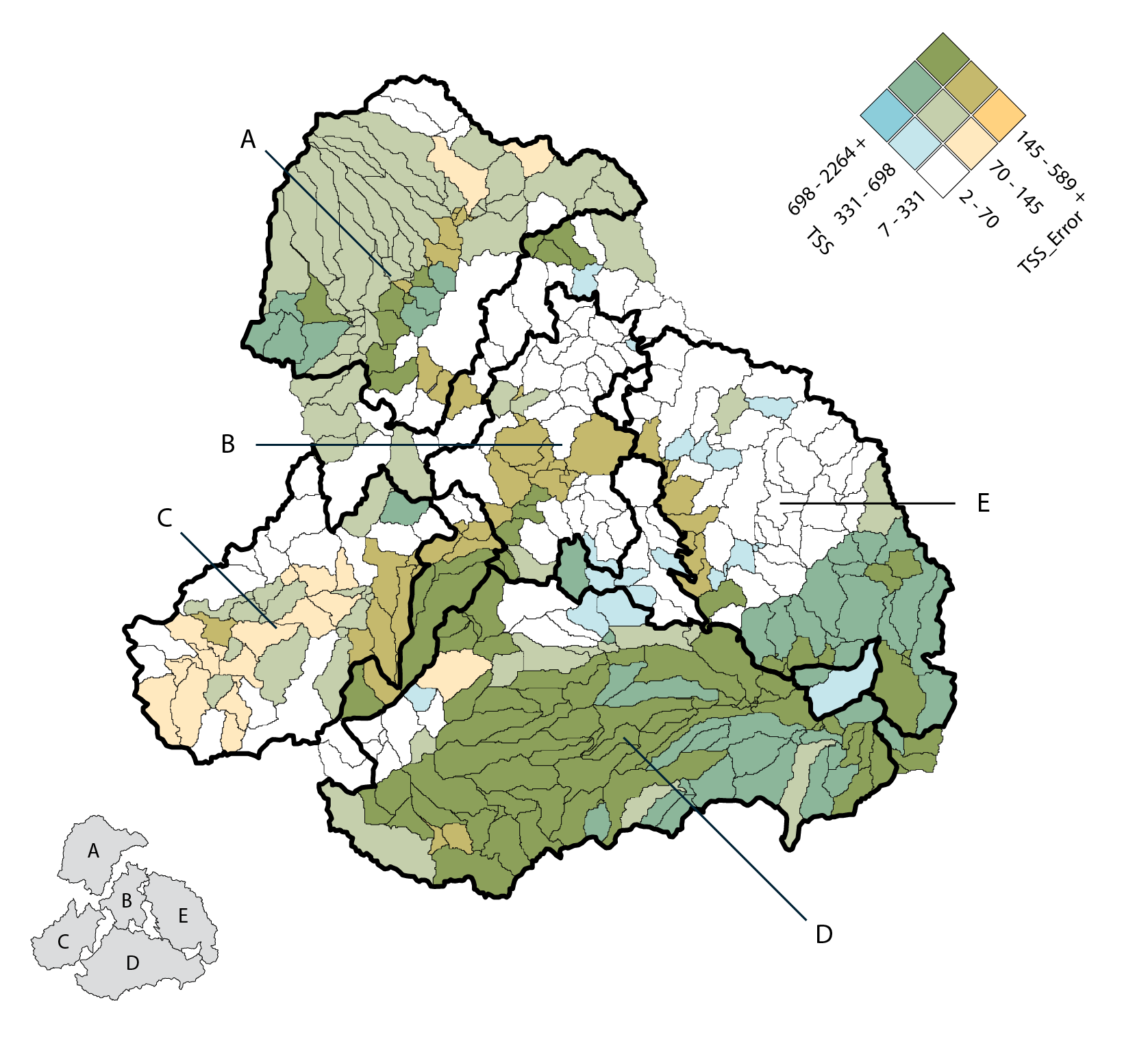} \\[2pt]
(a) 1992/1993 - Univariate & (b) 1992/1993 - Bivariate \\[8pt]
\includegraphics[width=0.4\textwidth]{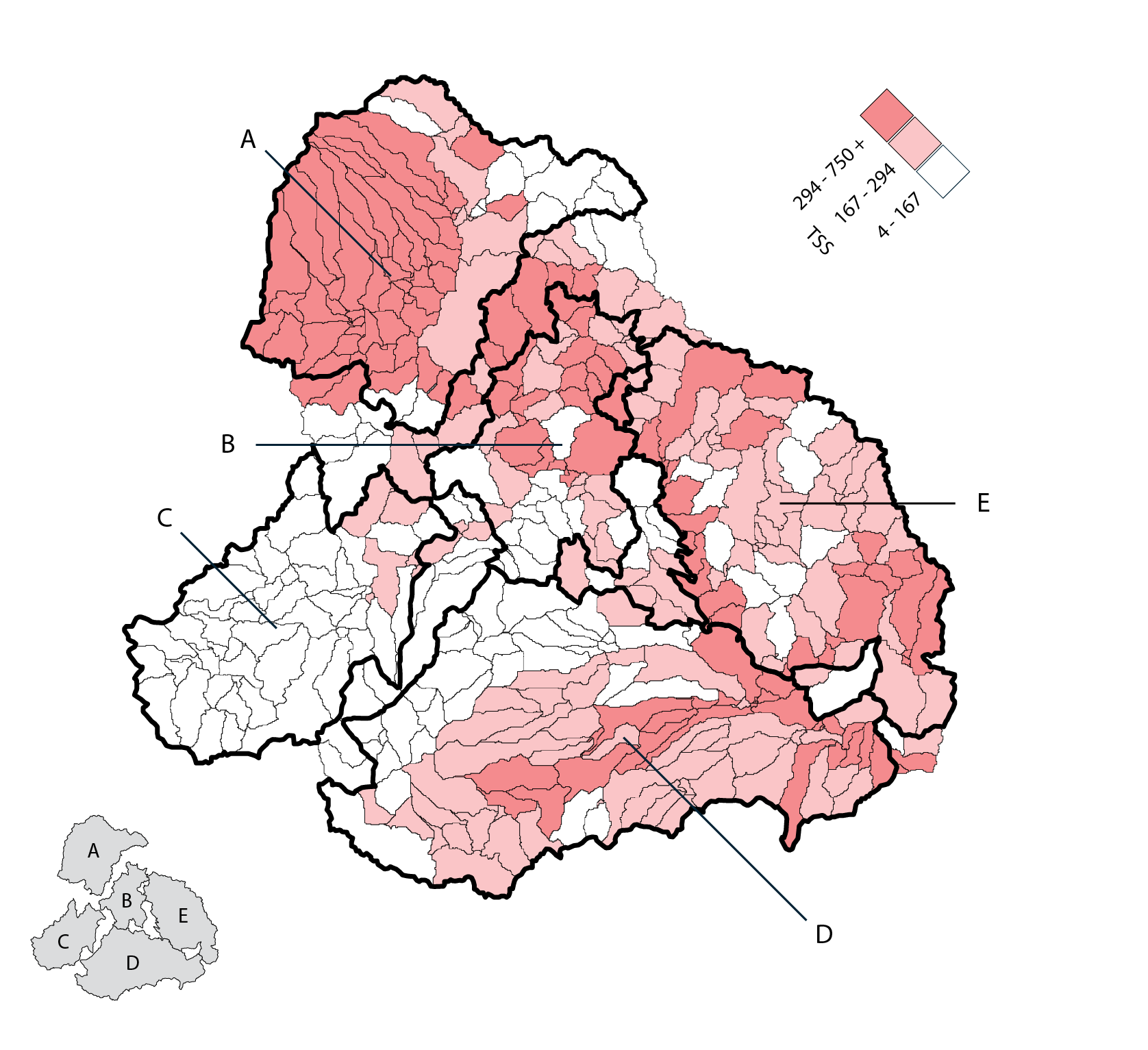} &
\includegraphics[width=0.4\textwidth]{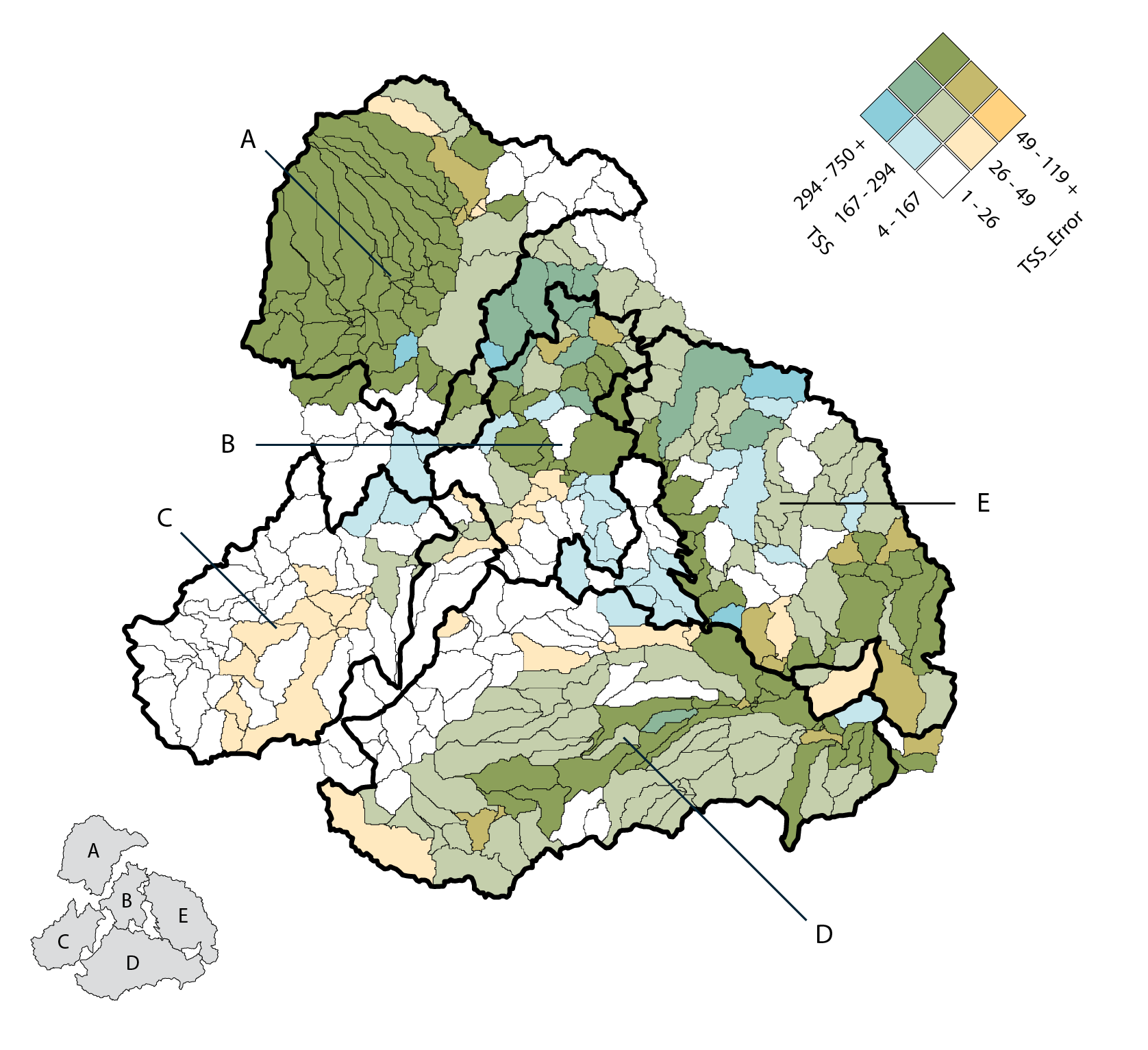} \\[2pt]
(c) 1999/2000 - Univariate & (d) 1999/2000 - Bivariate \\[8pt]
\includegraphics[width=0.4\textwidth]{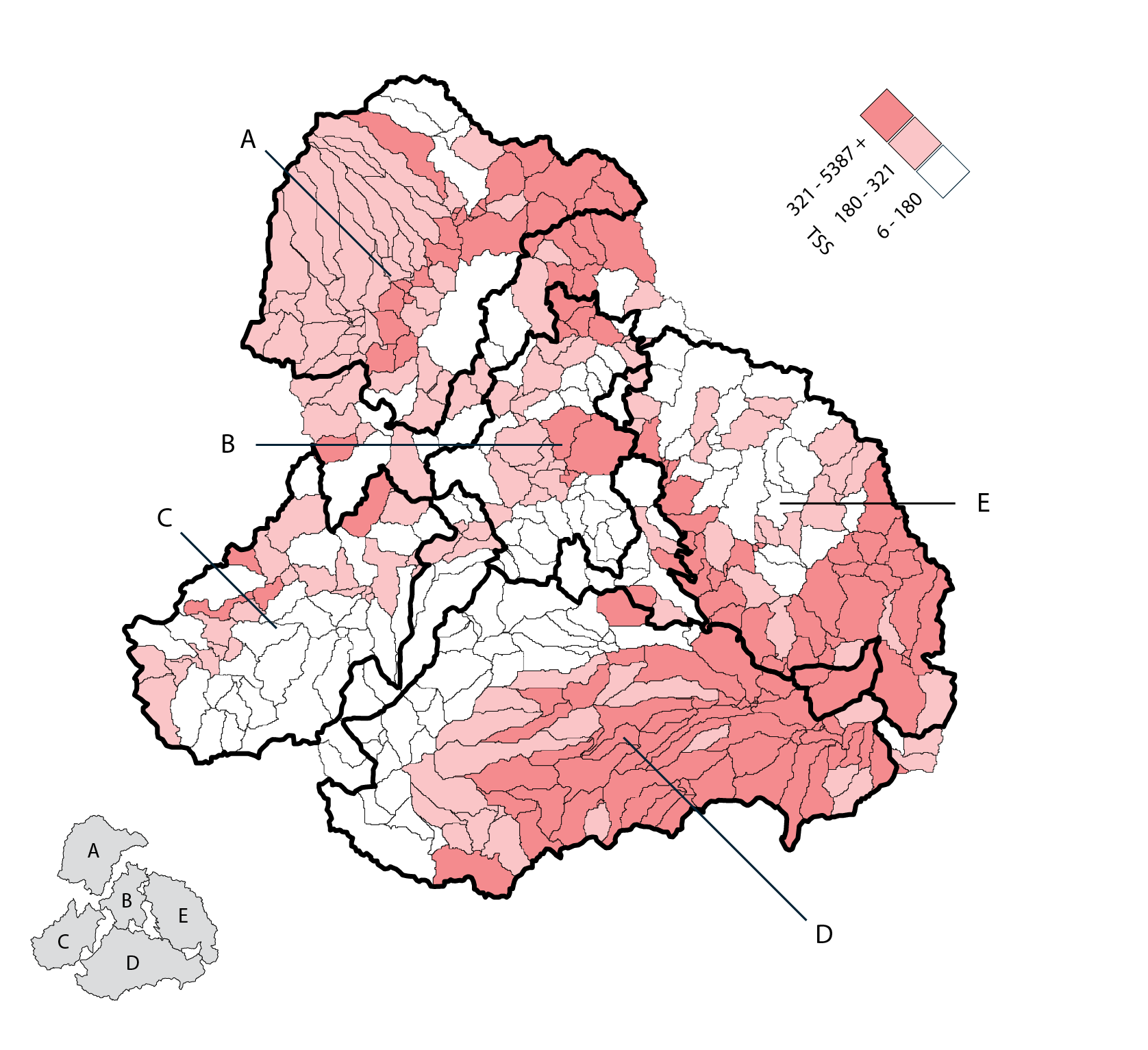} &
\includegraphics[width=0.4\textwidth]{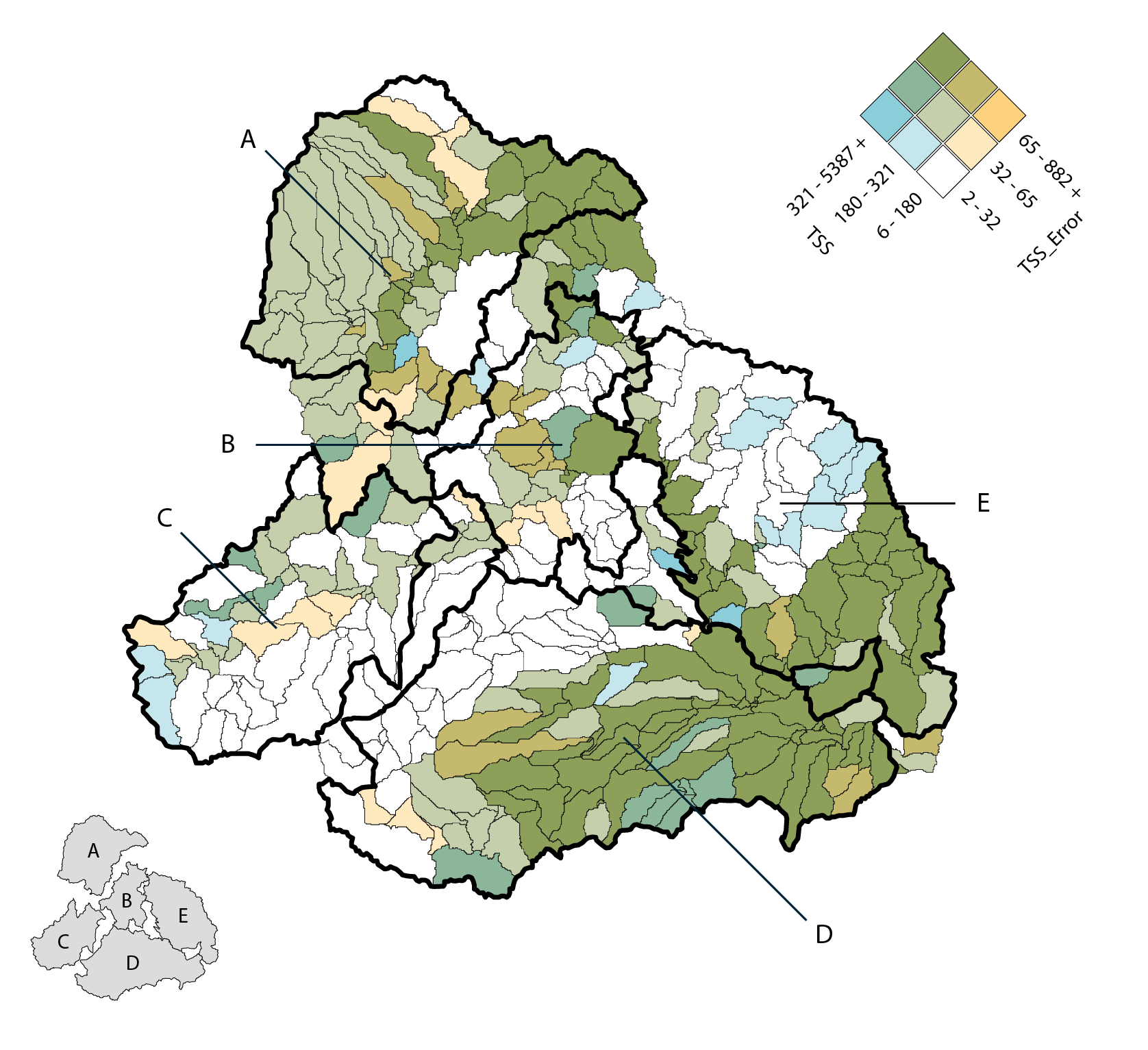} \\[2pt]
(e) 2001/2002 - Univariate & (f) 2001/2002 - Bivariate \\
\end{tabular}
\caption{The map stimulus included in the survey showing TSS estimates (left) and estimates with uncertainty (right), 1992 to 2001.}
\label{fig:tss_uncertainty1}
\end{figure}

\begin{figure}[htpb]
\centering
\begin{tabular}{cc}
\includegraphics[width=0.4\textwidth]{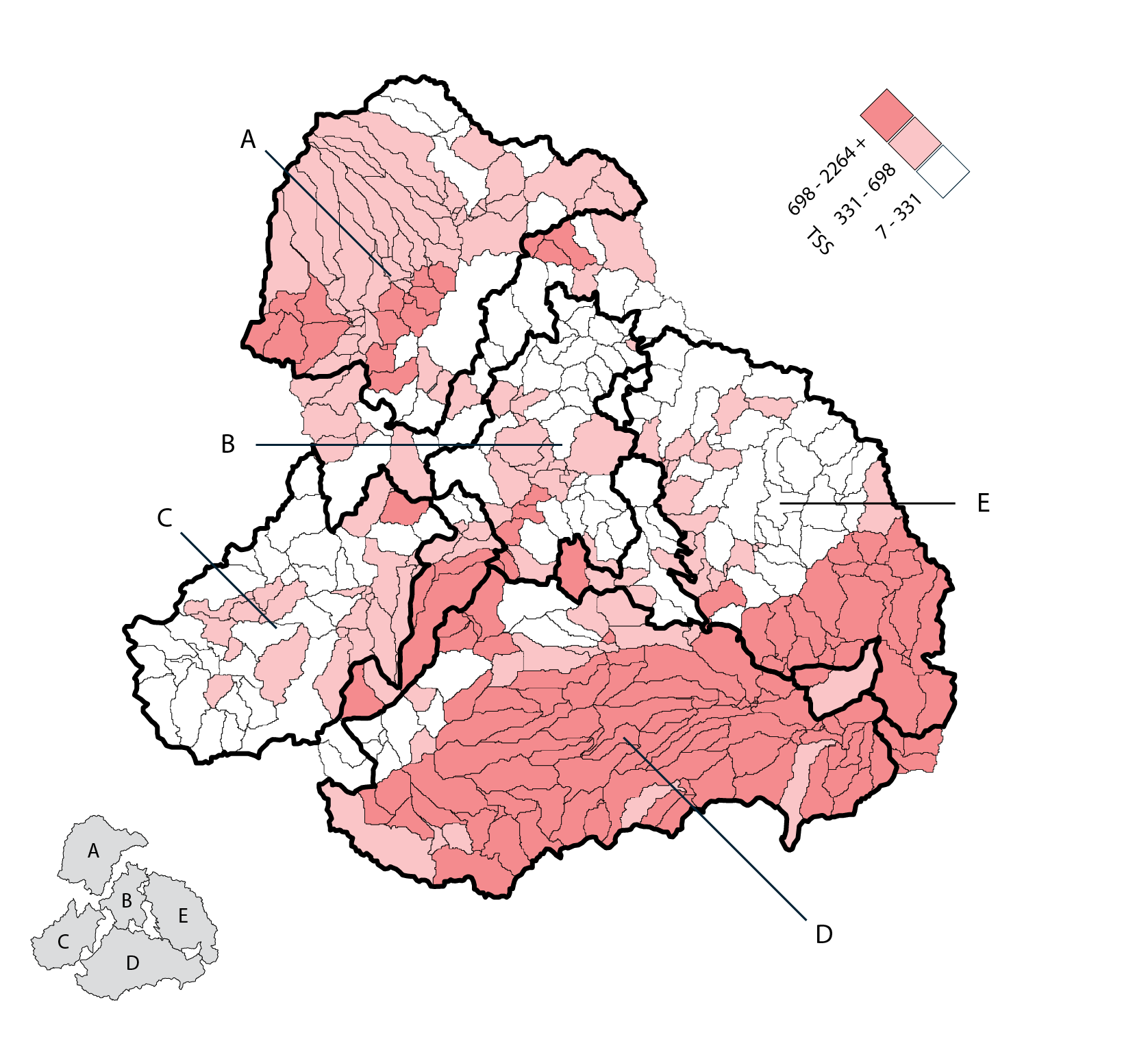} &
\includegraphics[width=0.4\textwidth]{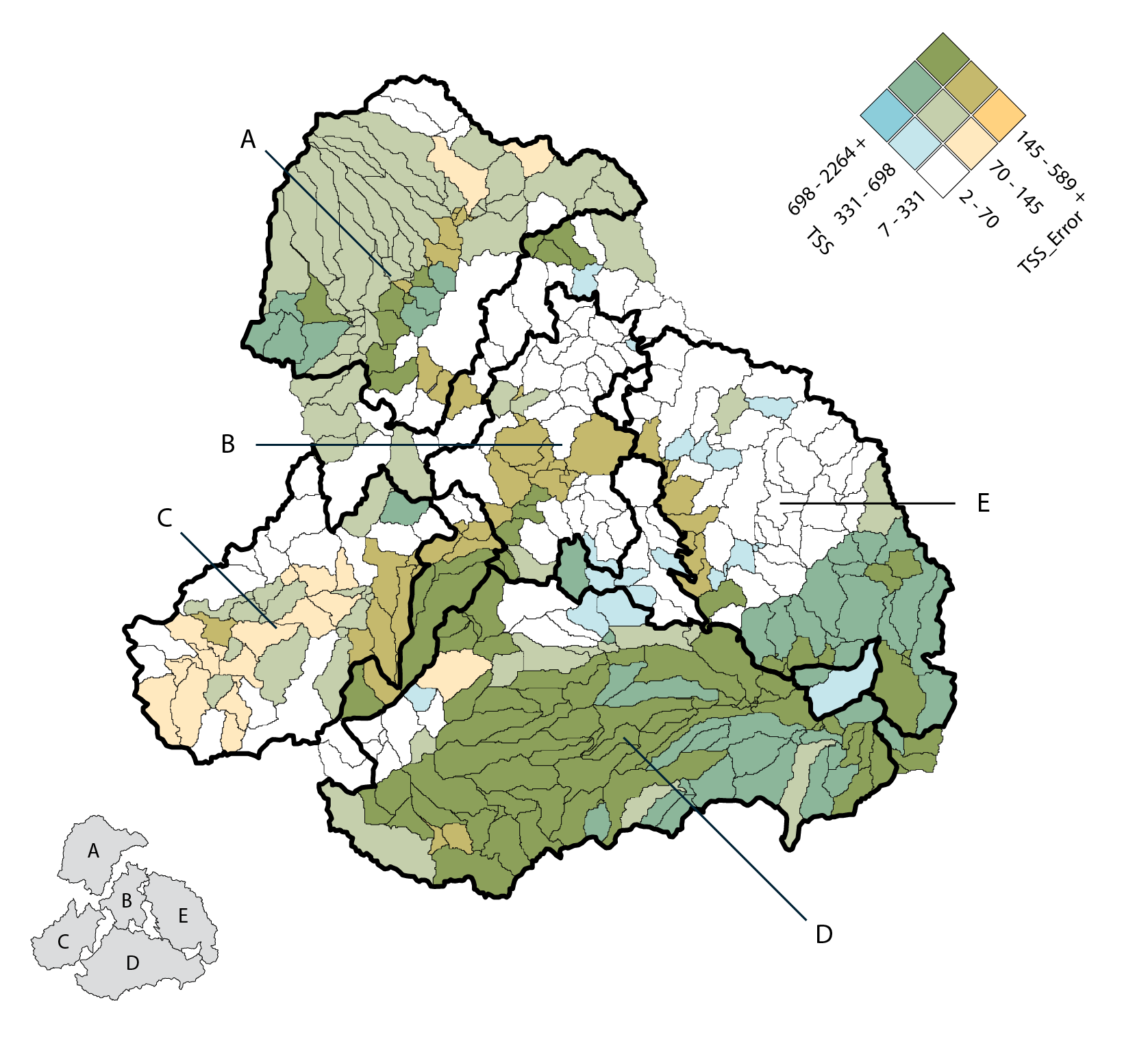} \\[2pt]
(a) 2002/2003 - Univariate & (b) 2002/2003 - Bivariate \\[8pt]
\includegraphics[width=0.4\textwidth]{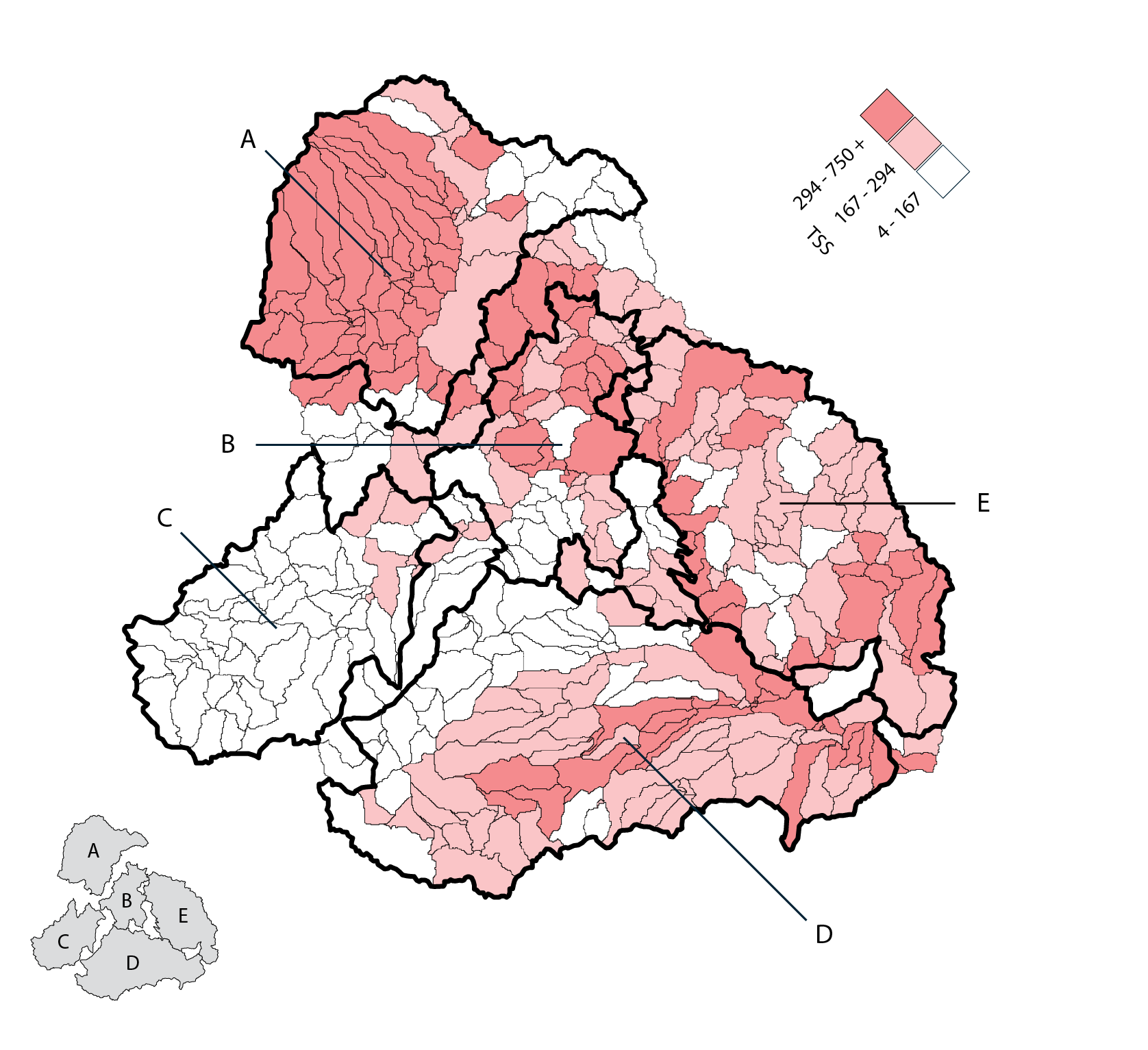} &
\includegraphics[width=0.4\textwidth]{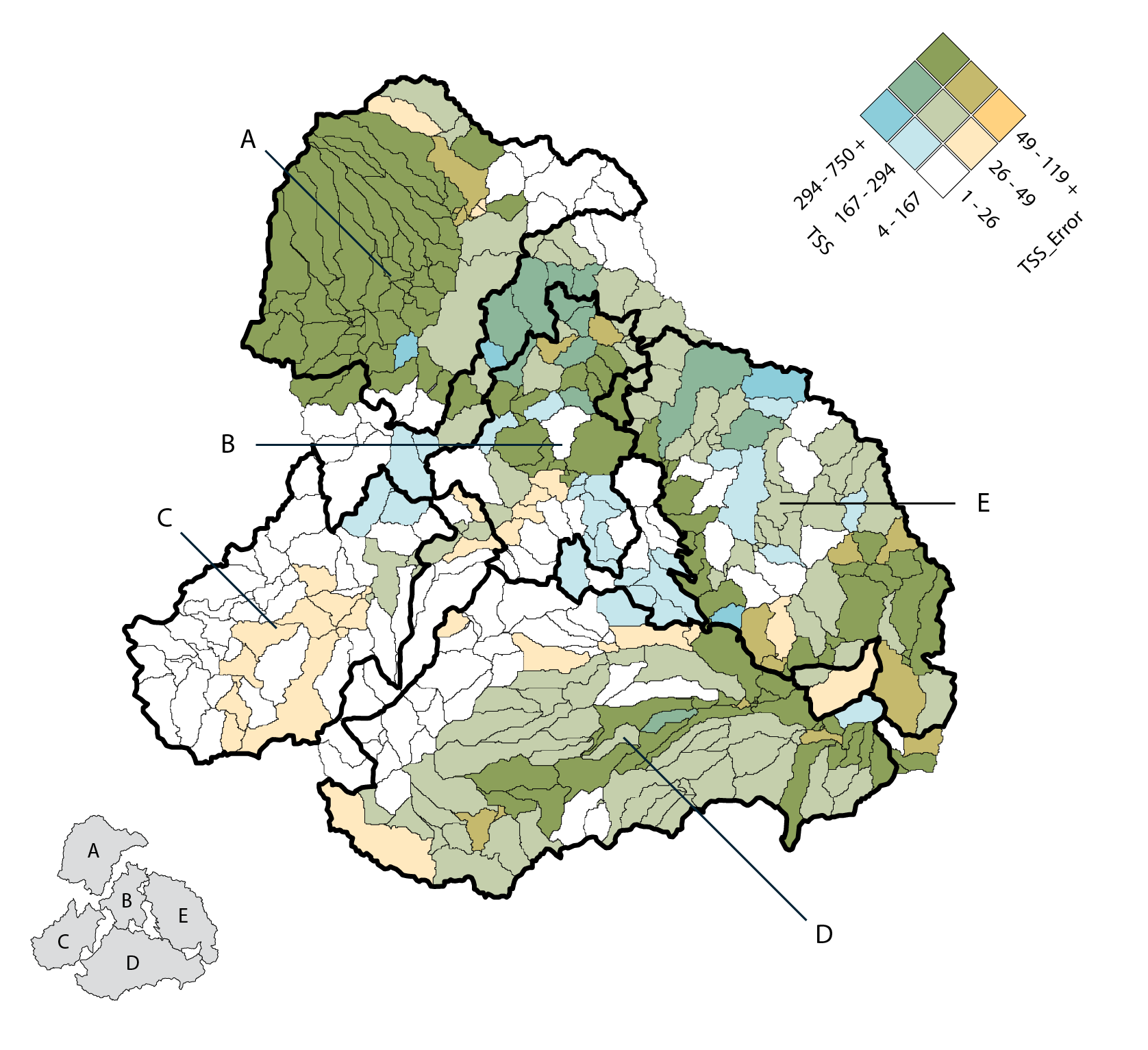} \\[2pt]
(c) 2005/2006 - Univariate & (d) 2005/2006 - Bivariate \\[8pt]
\end{tabular}
\caption{The map stimulus included in the survey showing TSS estimates (left) and estimates with uncertainty (right), 2002 to 2005.}
\label{fig:tss_uncertainty2}
\end{figure}

\subsection{Survey for User Study}\label{subsec:surveymeth}

A survey instrument was designed and implemented using Microsoft Forms, with secure information storage in accordance with an approved Ethics and Privacy Review (see Section \ref{sec:ethics}), to ensure sensitive and personal information was handled appropriately. Survey questions targeted both quantitative and qualitative information from participants, including demographic information, pre-existing familiarity with the GBR, and how visualisations of catchments were used in decision-making. 

A pilot study was conducted with seven colleagues to test the survey and ensure it met the study aims. From the pilot, we received feedback indicating the need to better clarify the catchment regions being considered, given the overall visual complexity of the information, regions, and sub-regions. This led to the inclusion of a grey-scale labelled map of the regions. We also received suggestions around the use of the Coblis colour blindness simulator (https://www.color-blindness.com/coblis-color-blindness-simulator/) to test different perceptions of colour. The authors incorporated feedback into a final version of the survey (see Supplementary Information \ref{app:survey}).

Before commencing the survey, participants undertook three short tutorials designed to familiarise themselves with the prioritisation task. Tutorials A and B introduced the bivariate colour scheme using a fictitious ice-cream sales dataset, while Tutorial C required participants to rank sales locations on a map spatially. Participants were then introduced to the GBR case study, including the role of TSS in reef health and the importance of sampling to monitor changes in TSS across catchments and through time.  

Following this introduction, participants viewed ten stimulus maps of the Upper Burdekin subcatchment (Figures \ref{fig:tss_uncertainty1} and \ref{fig:tss_uncertainty2}). The visualisations used predictions of TSS and their associated uncertainty estimates that were estimated in \cite{Gladish2016} for the years 1992/1993, 1999/2000, 2001/2002, 2002/2003 and 2005/2006. Each reporting year spanned the start of July to the end of June of the following year and represented an Australian financial year. For each stimulus, participants were asked to rank five predefined regions (A-E) according to where future funding for water quality sampling should be prioritised. The stimulus set included one univariate and one bivariate map for each of the five years. 

To examine the role of contextual factors such as domain expertise and familiarity with statistical methods, the task intentionally did not define an objectively correct ranking for each year. Participant ranking priorities could therefore depend on their interpretation of predicted TSS, uncertainty, and domain knowledge. Thus, the study examines how rankings differed between representations rather than ranking against a ``correct" answer.

TSS estimates were presented to respondents in two formats (Figures \ref{fig:tss_uncertainty1} and \ref{fig:tss_uncertainty2}): a univariate, single graduated colour representing the TSS estimates only (left panel), and a bivariate colour scheme representing TSS estimates and uncertainty (right panel). The univariate map used a graduated scale of white (low TSS) to red (high TSS), while the bivariate map blended colours representing the TSS estimate (white to blue) and associated uncertainty (white to orange) as depicted by the 3$\times$3 rotated legend. These colours were chosen using a popular colour blindness tool (https://www.color-blindness.com/coblis-color-blindness-simulator/). Numerous bivariate colour combinations and maps were generated using Vizumap, and each of these was assessed using the colour blindness simulator, assessing the ability to differentiate at least some visual information for a number of different forms of colour blindness. The blue-yellow to green colour scheme was selected as it offered at least some ability to discriminate between all referenced types of colour blindness according to the tool.

After ranking the stimulus maps, participants provided free text feedback on the usefulness of uncertainty information in their decision-making, the logic they used to determine sampling priorities, and whether this logic changed over the course of the study. Lastly, respondents were asked for any further comments. 

Participants were recruited using snowball sampling, starting with the authors' network and extending to public advertisements placed on LinkedIn, where interested participants could contact the lead author to participate in the study. Surveys were sent out in two streams over the course of approximately three months to ensure participants had ample time to respond. Follow-up emails were also sent to ensure engagement with as many participants as possible. In total, 39 participants were recruited. All participants completed ten within-subject trials comprising five years crossed with two map types. Participants were randomly assigned to begin with either a bivariate (Experiment A, 22 participants) or univariate (Experiment B, 17 participants) map. Random assignment helped minimise potential bias arising from initial map presentation. Microsoft Forms does not allow for randomisation of question order for a subset of the survey, so participants in each experiment responded to the ten stimuli in the same order. 

\subsection{Statistical Analysis}\label{subsec:statanalmeth}

The statistical analysis consisted of an initial exploratory data analysis to examine the range of respondents surveyed and visual representations of their region preferences, followed by a formal investigation of map preferences using a log-linear regression model accompanied by formal testing to explore differences in preference rankings. 

An exploratory data analysis compared participant preferences across map years to determine whether maps showing uncertainty were preferred over univariate map representations when making decisions. Heatmaps were created to visually compare participant preferences of regions between the bivariate and univariate maps. The average changes in participants' rankings between the bivariate maps and univariate maps across the five study years were obtained by calculating preference change matrices for each participant and averaging them across all participants. 

Then, a paired comparison method to analyse participant preferences for each of the five maps in the survey was investigated.  We used the Bradley-Terry model \citep{Bradley1952} to fit a basic comparison model for each map, explore differences (if any) in mapping preferences, and, in particular, determine whether the bivariate mapping scheme that conveyed uncertainty led to a different ordering or spacing between the estimated worth rankings. 

In this paired-comparison approach, we used a preference method detailed in \cite{Hatzinger2012} to evaluate the ranked responses, where they use a pattern approach from \cite{francis2010modeling} for ranking. 
This approach occurs in a log-linear modelling framework to compare participant preferences and estimate an overall `worth' ranking for each choice. Each rank response is converted to a pattern  $\bm{y} = \left(y_{12}, y_{13}, \ldots, y_{J-1,J}\right)$ where $y_{ij}$  denotes 1 if object $i$ is preferred to object $j$ and $-1$ otherwise \citep{francis2010modeling}. The probability 
\[
P(\bm{y}) = P(y_{12}, y_{13}, \ldots, y_{J-1J}) = \prod_{i < j} P(y_{ij})
\]
where 
\begin{equation}\label{eq:pairedmodels2}
    P(Y_{ij} = y_{ij}|\pi_i, \pi_j) = \left(\frac{\pi_i}{\pi_i + \pi_j}  \right)^{(1 + y_{ij})/2} \left(\frac{\pi_j}{\pi_i + \pi_j}  \right)^{(1 - y_{ij})/2} = c_{ij} \left( \frac{\sqrt{\pi_i}}{\sqrt{\pi_j}}\right)^{y_{ij}} \, , 
\end{equation}
is modelled using maximum likelihood estimation techniques inside the prefmod R package \citep{prefmodpackage}. The quantity $c_{ij}$ in equation \eqref{eq:pairedmodels2} does not depend on $y_{ij}$.  The latent parameters $\pi_i$ and $\pi_j$ are called the \textit{worth parameters}, denoting the intrinsic \textit{worth} of options $i$ and $j$. A higher worth parameter is associated with a stronger preference or ranking for the associated choice, and the space between rankings can be (loosely) interpreted to convey the relative distance between preferences. The sum of the worth rankings is constrained to sum to 1, so that an increase in one worth parameter induces a reduction in the other parameters in order to meet the constraint. Despite this, the spread between worth estimates for each region indicates a clearer consensus for the ranking order. For example, relatively clustered worth rankings of similar value indicate a smaller difference between preference choices than those with a larger spacing.

The R \texttt{prefmod} package \citep{prefmodpackage} was used to perform the analysis and compute the worth estimates resulting from each participant's relative preference, which can be visualised to identify preference changes between the univariate and bivariate mapping schemes. In addition, we explored whether having familiarity with the GBR led to changes in region ordering for the different maps. For preferences reported for each map year, we conducted a likelihood ratio test to compare whether a single common worth vector describes the preference pattern equally well across univariate and bivariate maps (the null hypothesis, $H_0$), against the alternative, $H_1$, where at least one region's estimated worth differs across the two map types. The missing data strategy was to use only complete responses, excluding responses with any missing values. This resulted in 38 preferences that were analysed for this study.

\subsection{Content Analysis}\label{subsec:contentmeth}

A content analysis \citep{Hsieh2005} was performed on the four free text survey questions to identify patterns in the decisions participants made when prioritising regions for funding in the GBR. This analysis involved creating a codebook of parent themes that related to how participants selected regions within maps and navigated between having uncertainty explicitly visualised or not to assist with their choices. Parent themes and their sub-themes are shown in Appendix~\ref{app1} and covered topics such as concept and usability, catchment and statistical concepts, and visuals, comprising in total 36 sub-themes that text could be coded into. We opted for a manual process in identifying text that aligned with each theme and sub-theme, where two assessors independently rated the text for each of the questions. On completion of each independent assessment, assessors came together to discuss and adjust codes and definitions for consistency. Exploratory analyses were then conducted to uncover any strong relationships in the types of responses received. These analyses included simple tabulations of sub-themes and themes to look for strong alignment.

\section{Results}\label{sec:results}

A statistical analysis (Section \ref{subsec:sa}) and content analysis (Section \ref{subsec:contentanal}) were conducted on responses from 38 participants who ranked regions (A-E) across ten maps. Of these participants, 15 reported familiarity with the GBR, 34 held a university degree, and 24 possessed a graduate qualification or higher. Respondents were drawn from a range of sectors, including Academia/Research and Government Research (29), Government Non-research (5), Consulting (2), and other industries (2). Reported roles included research scientist, climate scientist, statistician, and managerial positions. Survey completion time averaged approximately 28 minutes. Participant comprehension of the tutorial material was high, with 36 out of 38 (94.7\%) participants correctly answering Tutorial C (Supplementary \ref{app:survey}).

\subsection{Statistical Analysis}\label{subsec:sa}
\subsubsection{Exploratory Data Analysis}\label{eda}

\begin{figure}[htpb]
    \centering
    \includegraphics[width=0.95\linewidth]{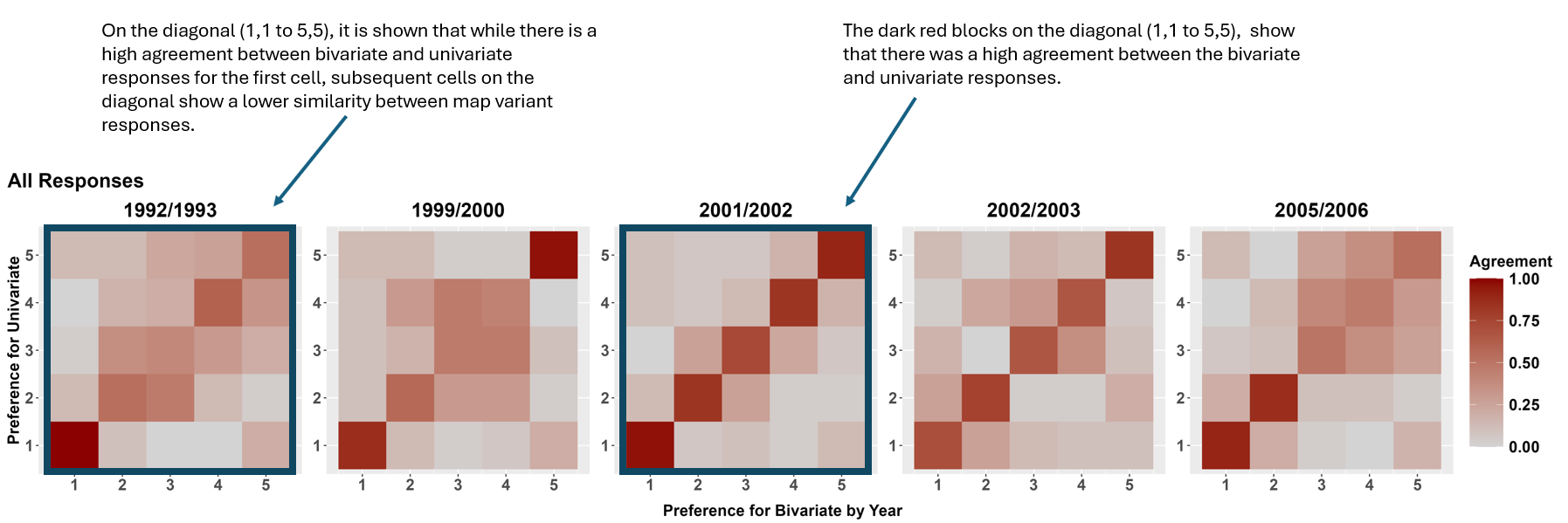}
    \caption{Heatmaps illustrating the average participant association between rankings assigned to regions using bivariate ($x$-axis) and univariate ($y$-axis) maps in each financial year (1992/1993, 1999/2000, 2001/2002, 2002/2003, and 2005/2006). Diagonal cells indicate agreement in rank between the map types, while off-diagonal cells indicate changes in ranking with/without inclusion of uncertainty information. Darker colours represent a higher proportion of participants assigning a given pair of rankings. Rankings increase from 1 to 5, where 1 represents the most preferred region and 5 the least preferred for prioritisation for further water quality sampling.}
    \label{fig:heatmap_all}
\end{figure}

Heatmaps (Figure \ref{fig:heatmap_all}) summarise changes in participants' rankings between the bivariate and corresponding univariate maps across the five study years. For each heatmap, the $x$-axis shows rankings assigned using the bivariate map, while the $y$-axis shows rankings assigned using the univariate map. Rankings range from 1 to 5, where 1 represents the highest priority region and 5 the lowest priority for further water quality sampling. Cells on the diagonal indicate that a region received the same ranking under both map types, while off-diagonal cells indicate a change in ranking following the inclusion of uncertainty information. Darker colours represent a higher proportion of participants assigning a particular combination of rankings. For example, if a participant's first-ranked preference in the bivariate map became their third-ranked preference in the univariate map, then the $(1,3)$ cell would take the value 1, while all other cells in that row would be 0. If rankings were identical across map types for all participants, all observations would lie on the diagonal, indicating complete agreement between the univariate and bivariate rankings.

In Figure~\ref{fig:heatmap_all}, the degree of agreement between bivariate and univariate preferences varies across survey years.  In the 2001/2002 financial year (Figure~\ref{fig:heatmap_all} (2001/2002)), there is strong agreement between the two sets of rankings, as indicated by the concentration of colour along the diagonal. In contrast, the 1992/1993 results (Figure~\ref{fig:heatmap_all} (1992/1993)) exhibit agreement primarily for the first-ranked preference, with substantial shifts among the remaining rankings.  The 1999/2000 financial year results (Figure~\ref{fig:heatmap_all} (1999/2000)) show that the highest and lowest ranked preferences remain largely unchanged, whereas the intermediate rankings display greater movement between the bivariate and univariate responses. These maps indicate differences among participants across the years and map types.

\begin{figure}[htpb]
    \centering
    \includegraphics[width=0.95\linewidth]{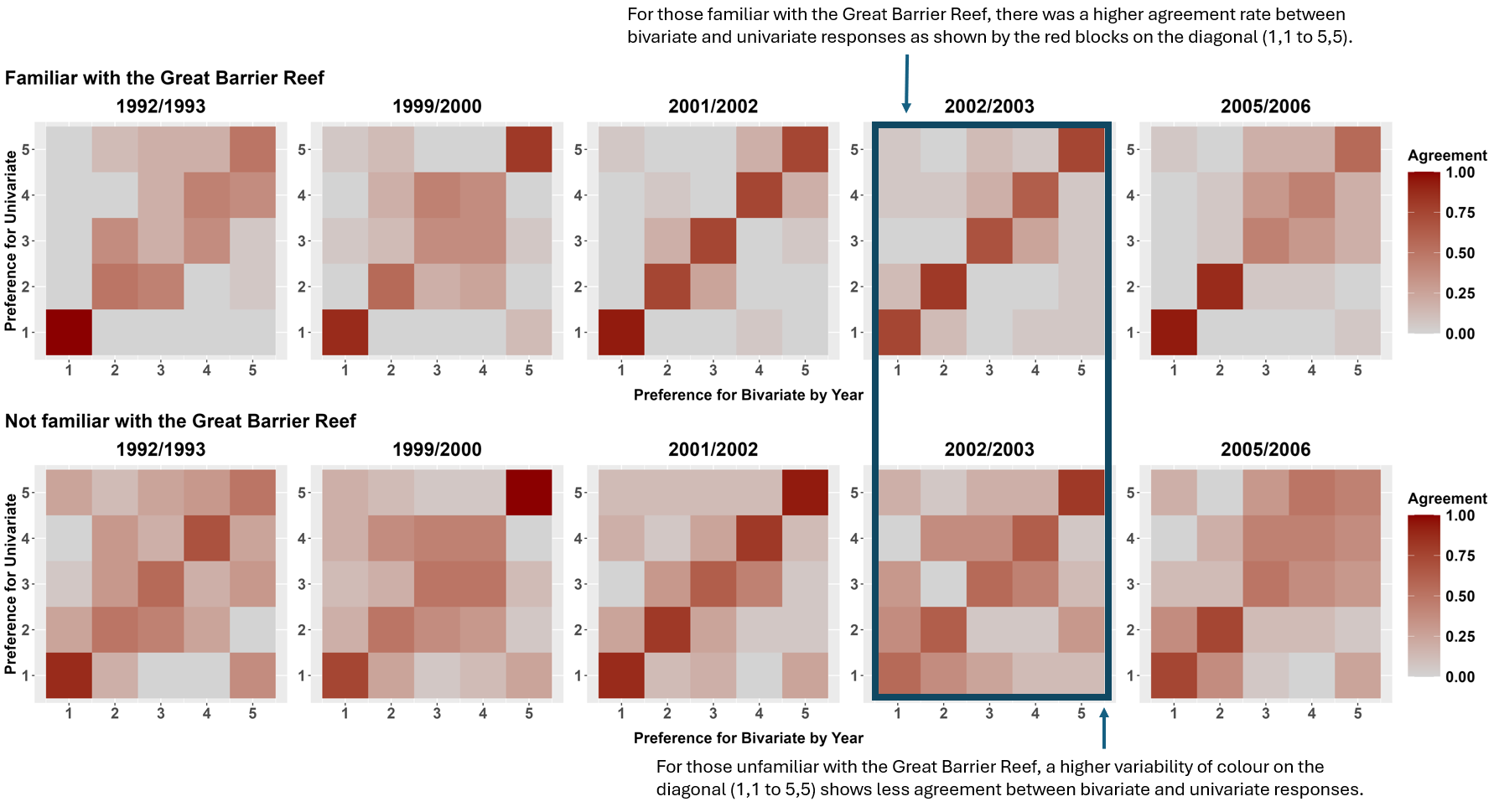}
    \caption{Heatmaps illustrating the average participant association between rankings assigned to regions using bivariate ($x$-axis) and univariate ($y$-axis) maps for each study year (1992/1993, 1999/2000, 2001/2002, 2002/2003, and 2005/2006) based on GBR familiarity.}
    \label{fig:heatmap_gbr}
\end{figure}

Given the GBR focus of the case study, we were interested in whether domain context influenced participants' ranking behaviour. Specifically, we explored whether familiarity with the GBR and sediment transport processes affected how participants interpreted and ranked the maps. Figure~\ref{fig:heatmap_gbr} presents heatmaps of ranking preferences across years, grouped according to participants' self-reported familiarity with the GBR. The top row represents participants who reported familiarity with GBR-related concepts (16/39), whereas the bottom row represents participants who reported no familiarity with these topics. 

Clear differences emerge between these two groups.  Participants familiar with the GBR produced ranking patterns that closely resemble those observed in Figure~\ref{fig:heatmap_all}, but with a more pronounced diagonal, indicating stronger agreement in ranking preferences. In contrast, participants with limited GBR familiarity exhibited less distinct diagonal patterns, with greater colour intensity in off-diagonal cells, reflecting increased variability in rankings. While the highest ranked preference in each year remained relatively consistent across both groups, there was notably less agreement in the ordering of the intermediate preferences among less familiar participants. This is especially evident in 2002/2003 (Figure~\ref{fig:heatmap_gbr} (2002/2003)), where the diagonal is lighter, and rankings are more dispersed across alternative positions. These findings suggest that familiarity with the GBR may influence participants' ability to interpret and infer patterns from the map stimuli, leading to greater consistency in rankings among those with relevant domain knowledge. 

\subsubsection{Log-linear Analysis}

Building on the exploratory data analysis, we formally evaluated whether the inclusion of uncertainty information and participants' GBR familiarity influenced regional ranking preferences.  Using the log-linear model described in Section~\ref{sec:methods} and implemented through the \texttt{prefmod} R package, five nested models were fit to the survey data for each map: (i) a model with no covariate effects, (ii) a model including map type only, (iii) a model including GBR familiarity only, (iv) an additive model containing both covariates, and (v) a model including both covariates and their interaction.  Likelihood ratio tests were used to compare nested models.  The interaction between map type and GBR familiarity was first assessed by comparing the additive and interaction models.  Where the interaction was not significant, the significance of each main effect was evaluated by comparing the additive model with the corresponding single-covariate model.

Table~\ref{tab:lrt} presents the likelihood ratio tests examining the effects of map type and GBR familiarity on regional preferences for each financial year. No significant interaction between map type and GBR familiarity was detected for any year, suggesting that the influence of map type on regional preferences did not differ according to participants' familiarity with the GBR. However, significant main effects were observed for some years, indicating that both the inclusion of uncertainty information and participants' self-reported GBR familiarity were associated separately with changes in ranking preferences.  

\begin{figure}[htpb]
\centering
\begin{tabular}{ccc}
\includegraphics[width=0.22\textwidth]{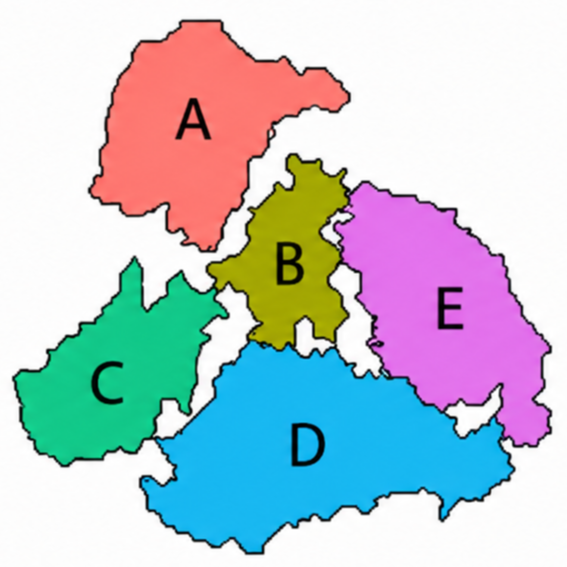} & 
\includegraphics[width=0.33\textwidth]{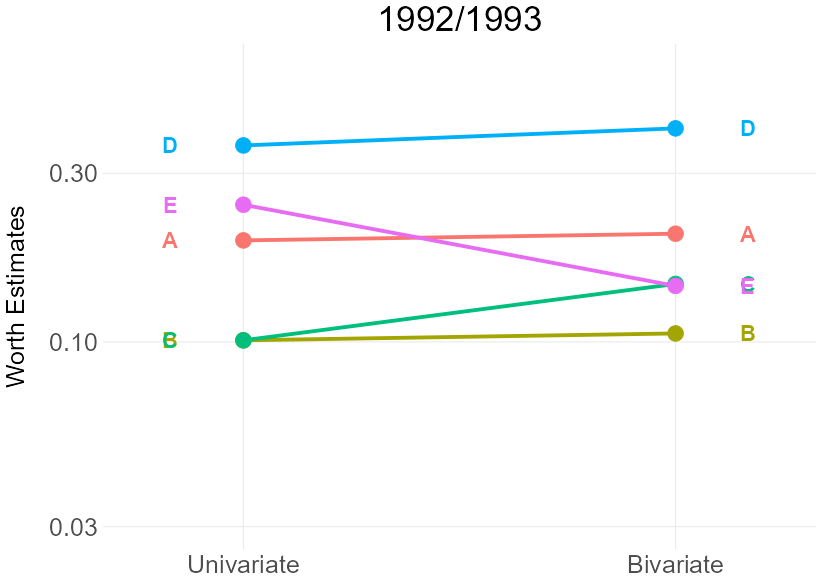} &
\includegraphics[width=0.33\textwidth]{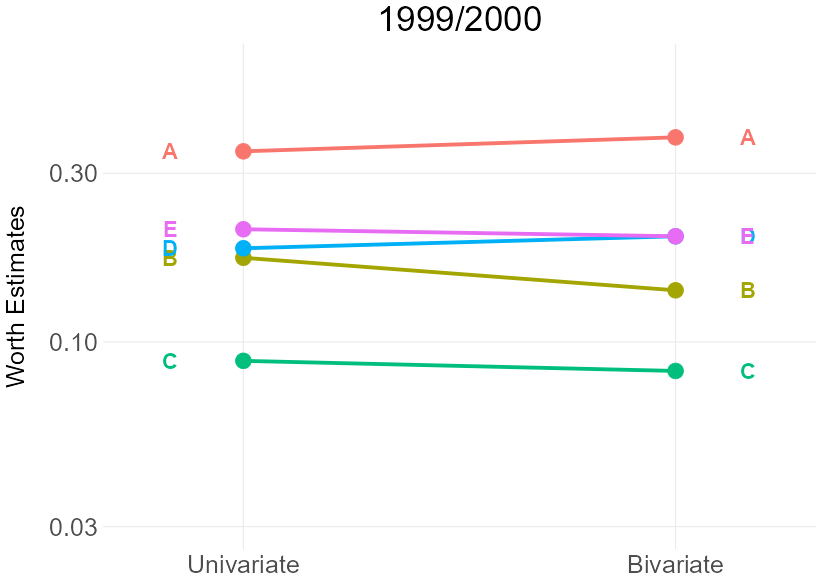} \\[2pt]
(a)   & (b) & (c) \\[8pt]
\includegraphics[width=0.33\textwidth]{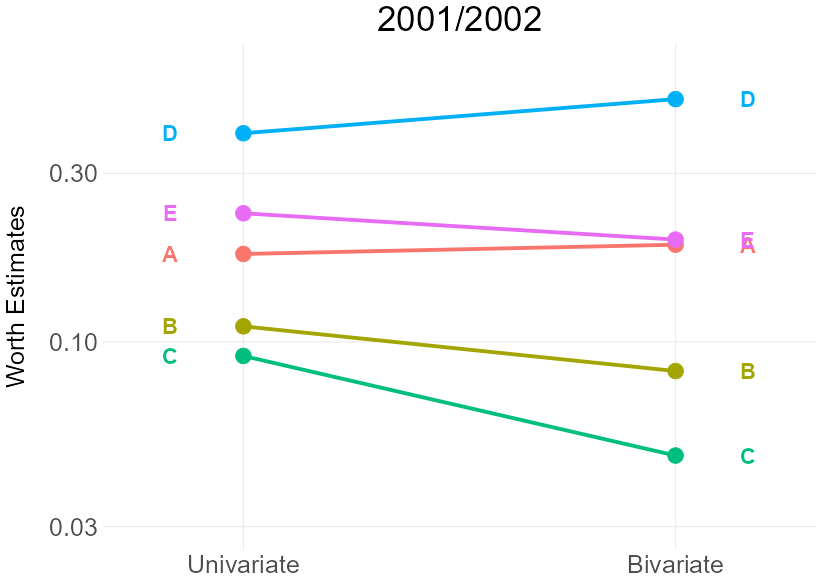} &
\includegraphics[width=0.33\textwidth]{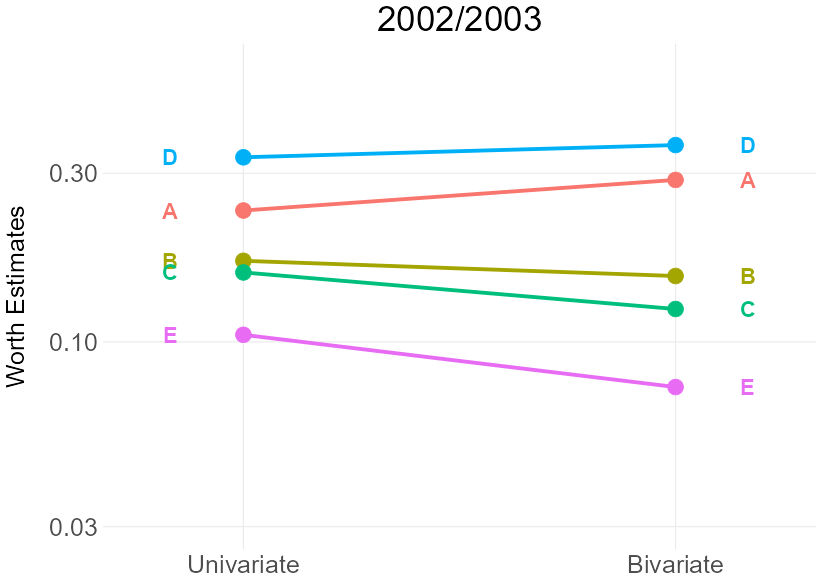} &
\includegraphics[width=0.33\textwidth]{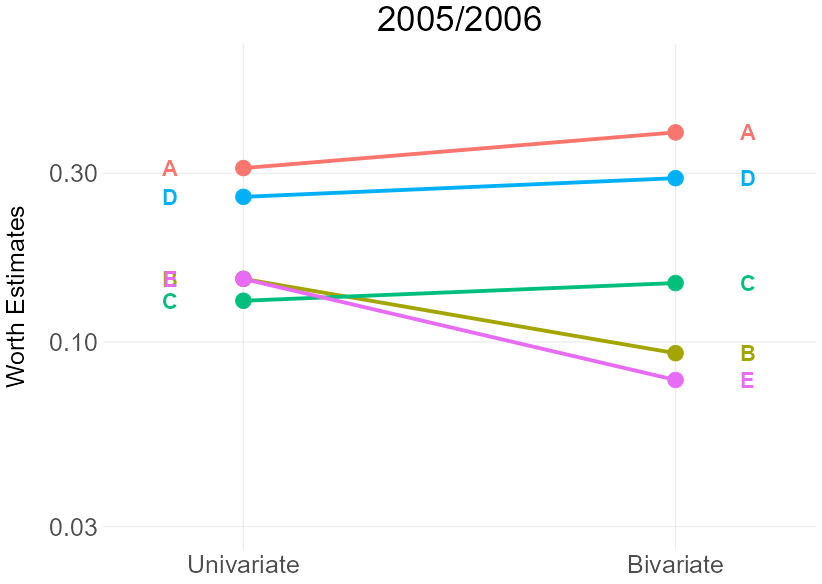}  \\[2pt]
(d) & (e)  &  (f)\\[8pt]
\end{tabular}
\caption{Results from the Bradley-Terry log-linear analysis showing worth estimates ((b)-(f)) for rankings of regions shown in (a) relating to each map type only.  Regions with higher worth estimates suggest stronger choices, while smaller estimates suggest that region choices were lower in priority.  Regions that appear close together suggest that participants ranked regions similarly.}
\label{fig:worth_mt}
\end{figure}

Figure~\ref{fig:worth_mt} presents worth estimates from models examining the effect of map type (univariate or bivariate) on regional preferences for each study year. The worth estimates indicate changes in preferences between map types for the 1992/1993 and 2005/2006 maps. For 1992/1993, the separation between worth estimates was greater for the highest-ranked region under the bivariate map than under the univariate map, suggesting stronger discrimination among preferences when uncertainty information was included. For 2005/2006, larger differences in worth estimates were evident among regions B, C, and E. Across all years, the highest-ranked region remained relatively stable, while differences between map types were more apparent in the ordering and relative separation of worth estimates for the remaining regions.

\begin{table}[htbp]
\centering
\caption{Likelihood ratio tests for (1) the effects of map type, and (2) the effects of map type and GBR familiarity on regional preferences for each year. }
\label{tab:lrt}
\begin{threeparttable}
\begin{tabular}{llccl}
\toprule
Year & Effect & $\chi^2$ & $p$ & \\
\midrule
\multirow{4}{*}{1992/1993}
 & Map type $\times$ Familiarity & 3.89 & 0.421 & \\
 & Map type (additive)  & 16.0 & $<$0.001 & *** \\
 & Familiarity (additive) & 19.2 & $<$0.001  & ***\\ 
\midrule
\multirow{4}{*}{1999/2000}
 & Map type $\times$ Familiarity & 2.21 & 0.697 & \\
 & Map type (additive)  & 2.02 & 0.733 & \\
 & Familiarity (additive) & 13.0 & 0.011 & * \\
\midrule
\multirow{4}{*}{2001/2002}
 & Map type $\times$ Familiarity & 4.55 & 0.337 & \\
 & Map type (additive)  & 6.25 & 0.181 & \\
 & Familiarity (additive) & 5.18 & 0.269 & \\
\midrule
\multirow{4}{*}{2002/2003}
 & Map type $\times$ Familiarity & 1.59 & 0.811 & \\
 & Map type (additive)  & 4.46 & 0.347 & \\
 & Familiarity (additive) & 20.4 & $<$0.001 & ***\\
\midrule
\multirow{4}{*}{2005/2006}
 & Map type $\times$ Familiarity & 1.25 & 0.869 & \\
 & Map type (additive)  & 16.5 & $<$0.001 & ***\\
 & Familiarity (additive) & 16.5 & $<$0.001 & ***\\
\bottomrule
\end{tabular}
\begin{tablenotes}
\small
\item \textit{Note.}  \textit{Map type $\times$ familiarity} tests the full interaction model against the additive model (map type + familiarity); a significant interaction indicates the effect of map type differs by GBR familiarity, and the additive-model \textit{Map type} and \textit{Familiarity} rows below it should not be interpreted as independent effects in that case (marked `---'). \textit{Map type (additive)} and \textit{Familiarity (additive)} test each term's contribution within the additive model, holding the other covariate's effect in the model. All tests have 4 degrees of freedom. $^{*}p<.05$, $^{**}p<.01$, $^{***}p<.001$.
\end{tablenotes}
\end{threeparttable}
\end{table}

\begin{figure}[htpb]
\centering
\begin{tabular}{ccc}
\includegraphics[width=0.22\textwidth]{assets/regions-coloured.png} & 
\includegraphics[width=0.33\textwidth]{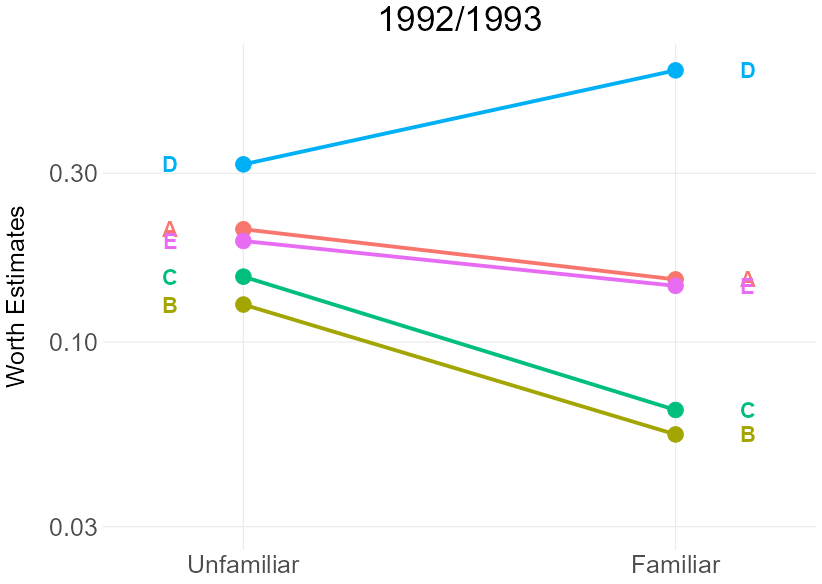} & 
\includegraphics[width=0.33\textwidth]{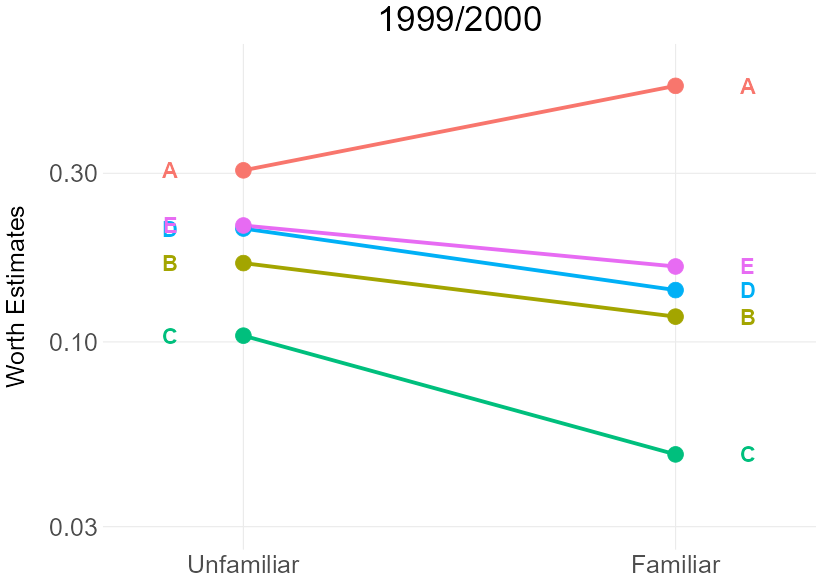}  \\[2pt]
(a)  & (b)  & (c)  \\[8pt]
\includegraphics[width=0.33\textwidth]{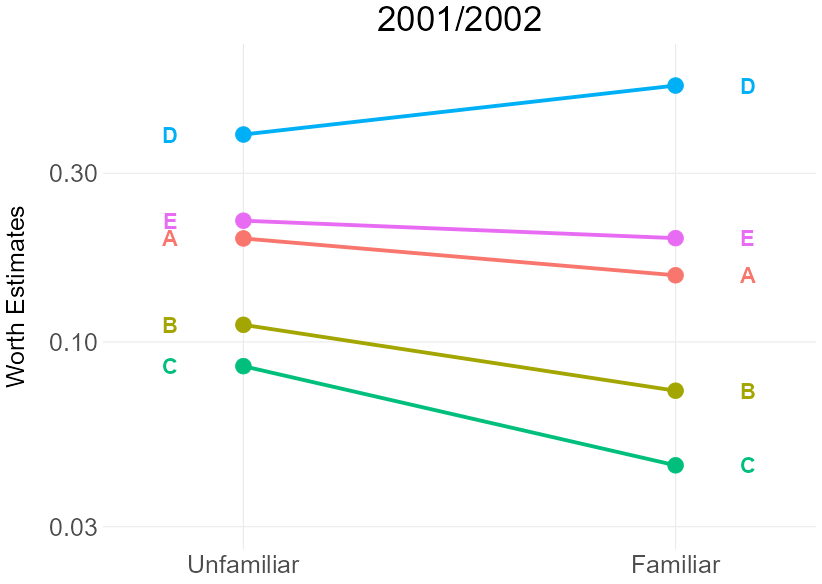}  & 
\includegraphics[width=0.33\textwidth]{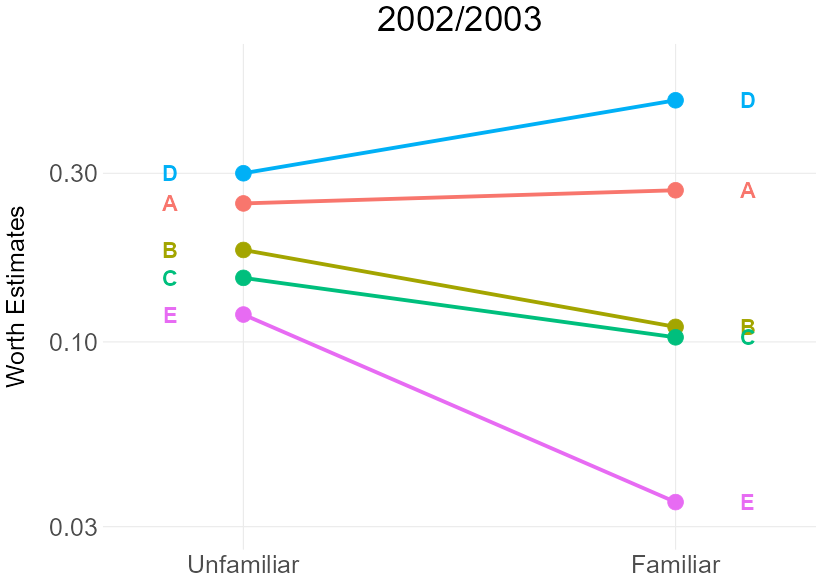} &
\includegraphics[width=0.33\textwidth]{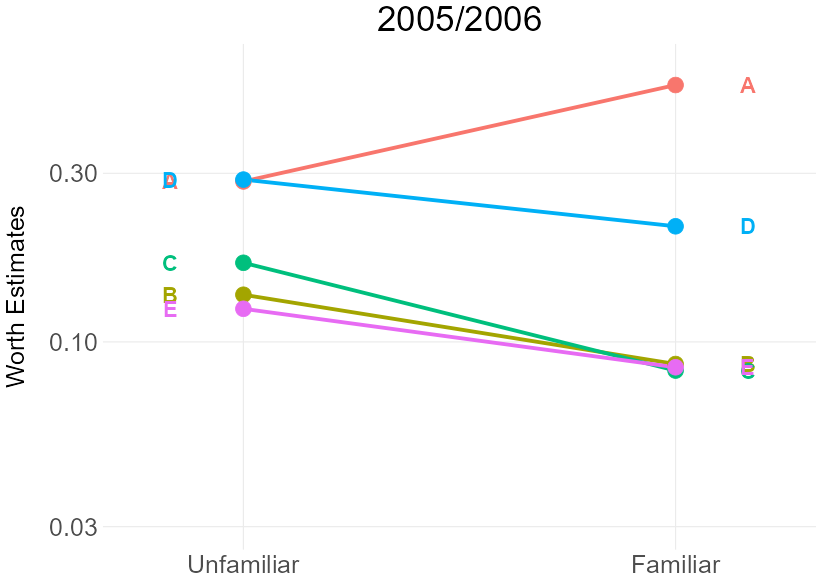}  \\[2pt]
 (d)  & (e)  & (f)  \\[8pt]
\end{tabular}
\caption{Results from the Bradley-Terry log-linear analysis showing worth estimates ((b)-(f)) for rankings of regions shown in (a) relating to GBR familiarity only. Regions with higher worth estimates suggest stronger choices, while smaller estimates suggest that region choices were lower in priority.  Regions that appear close together suggest that participants ranked regions similarly.}
\label{fig:worth_mtF}
\end{figure}

Figure~\ref{fig:worth_mtF} presents worth estimates from the log-linear analysis stratified by participants' self-reported familiarity with the GBR. Across all years, the spread of worth estimates among the five regions was generally larger for participants familiar with the GBR (0.04-0.59) than for those without GBR familiarity (0.09-0.39), indicating stronger differentiation between regions for those who were familiar.   Instances of explicit switching of region ordering preference were visible in 1992/1993 and 2005/2006.  A notable difference occurred in 2005/2006, where participants familiar with the GBR assigned the highest worth to region A, whereas those without GBR familiarity showed little distinction between regions A and D.

\subsection{Content Analysis}\label{subsec:contentanal}

\begin{figure}[htbp]
\centering
\begin{tabular}{p{0.42\textwidth}p{0.42\textwidth}}
Was it useful to have uncertainty information & What logic did you use for each type of graph\\
when making decisions? (9 codes) &   to determine the ordering? (9 codes)  \\[8pt]
{\centering\includegraphics[width=0.42\textwidth]{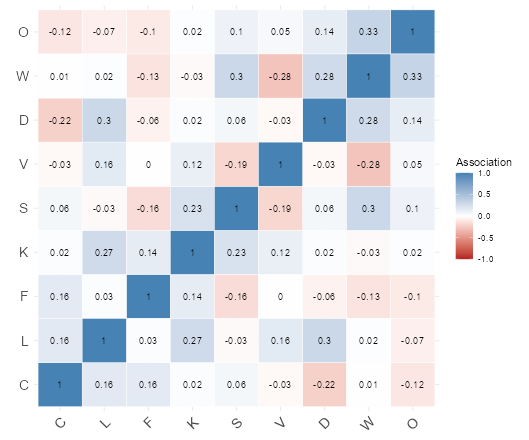}\par} &
{\centering\includegraphics[width=0.42\textwidth]{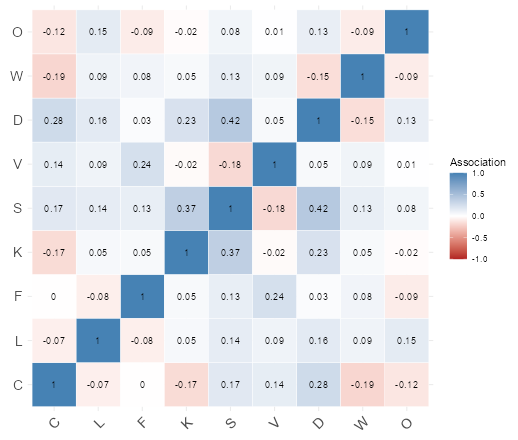}\par} \\[2pt]
{\centering (a)\par} & {\centering (b)\par} \\ \\[8pt] 
Did the logic of your ordering change from  & Any further comments or thoughts? (8 codes)\\
your first assessment to your last? (7 codes) & \\[8pt] 
{\centering\includegraphics[width=0.42\textwidth]{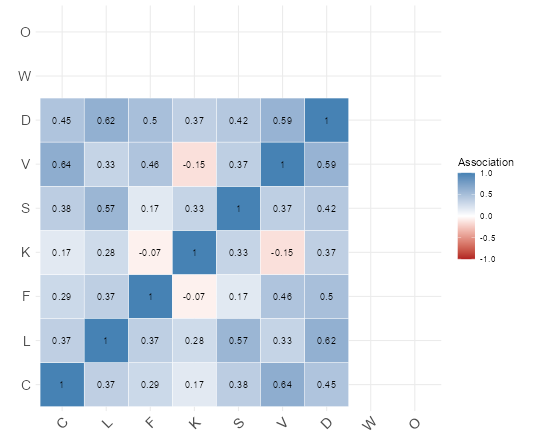}\par} &
{\centering\includegraphics[width=0.42\textwidth]{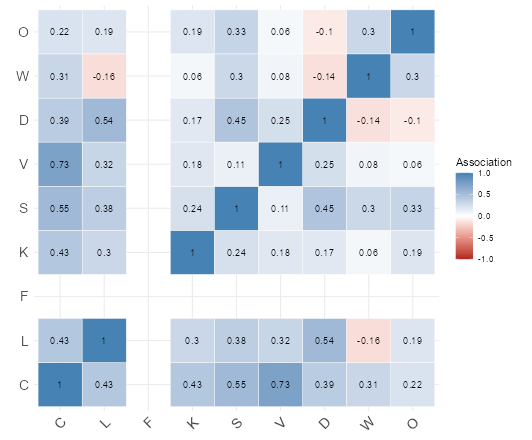}\par} \\ [2pt]
{\centering (c)\par} & {\centering (d)\par} \\
\end{tabular}
\caption{Association heatmaps showing the relationships between parent codes for each question where a text-based response was captured.  The associations are visualised as a heatmap using a graduated colour scheme from red (negative associations) to blue (positive associations), where darker shades of blue and red indicate associated parent codes in either a positive or negative direction, respectively.  Blank regions of figures indicate where no instances of the parent code were identified in the text-based response to the question.}
\label{fig:cor_Qs}
\end{figure}

We conducted a content analysis, as described in Section~\ref{subsec:contentmeth}, of the free-text survey data to explore synergies among respondents in terms of their appetite for including uncertainty in decision-making, as well as their receptiveness to having uncertainty visualised on a map to aid decision-making activities. The text fields from four questions focused on the usefulness of the uncertainty information being visually displayed on maps (Question 1), the logic used for ordering maps with and without uncertainty (Question 2), if and how the logic of ordering changed throughout the survey (Question 3), and any comments relating to the mapping exercise and study (Question 4). Using the codebook shown in Appendix ~\ref{app1}, we systematically analysed the free text fields and summarised the results in Table~\ref{tab:content_summary}. For each question, this table highlights the leading parent codes related to the content shared and the percentage of responses for each code used to help identify common themes and synergies. Figure~\ref{fig:cor_Qs} shows the parent code associations for each question, which were computed using Kendall's rank correlation coefficient to determine the association between codes within parent themes. Cells in each image are coloured according to a graduated colour scheme (red to blue), where red represents a correlation of -1 and blue represents a correlation of 1.  Blank regions in the heatmap indicate where no instances of the parent code were identified in the text-based response to the question.

\begin{table}[htpb]
\centering
\caption{Summary of content captured for each of the four questions using the codebook parent codes set out in Appendix~\ref{app1}. For each question, the table reports the number of mentions for each parent code and the percentage of all codes assigned to that question that were attributed to that parent code.}
\label{tab:content_summary}
\begin{tabular}{l|rrrr}\hline
Parent Codes             & Q1: Usefulness &  Q2: Logic & Q3: Change & Q4: Comments \\ \hline
Cognitive Load \& Usability (C) & 55 (22\%)      & 16 (7\%)   &  21 (33\%) & 40 (30\%)  \\
Location (L)             & 18 (7\%)       & 27 (12\%)  &  3 (3\%)   & 7 (5\%) \\
Other Factors (F)        & 4 (2\%)        & 5 (2\%)    &  2 (3\%)   & 0 (0\%)\\
Catchment Concepts (K)   & 16 (6\%)       & 24 (11\%)  &  3 (5\%)   & 8 (6\%) \\
Statistical Concepts (S) & 76 (30\%)      & 81 (37\%)  &  15 (23\%) & 27 (20\%) \\
Visuals (V)              & 24 (9\%)       & 28 (13\%)  &  13 (20\%) & 36 (27\%)\\
Decision (D)             & 35 (14\%)      & 30 (14\%)  &  7 (11\%)  & 6 (5\%) \\
Why or Purpose (W)       & 21 (8\%)       &  6 (3\%)   &  0 (0\%)   & 4 (3\%) \\
Optimisation (O)         & 4 (2\%)        &  3 (1\%)   &  0 (0\%)   & 4 (3\%) \\ \hline
\end{tabular}
\end{table}

The top themes elicited by the first question -- the usefulness of uncertainty information when making decisions -- concentrated on statistical concepts (S: S2), usability and cognitive capability when presented with a bivariate map incorporating uncertainty (C: C1), and decision focus when presented with these maps (D: D1).  Sentiments around uncertainty, decision relevance, and where to place more effort dominated conversations, with comments like ``Uncertainty values are integral to good decision making" and ``One needs to sample in regions of high uncertainty to reduce the uncertainty", indicating that having uncertainty information provides a useful perspective.  This was echoed in quantitative responses around the usefulness of uncertainty, where 21 participants (54\%) said uncertainty was extremely useful for decision-making, with 7 (18\%) indicating it was moderately useful. The remainder of participants indicated that uncertainty was either somewhat useful or not useful at all, with response rates of 9 (23\%) and 2 (5\%), respectively.  Comments that aligned with these responses tended to ask for more information, claiming that it would be ``better to make more informed choices about funding", or felt confused as they ``could not figure out how to best use the uncertainty information ...", while others commented on the need to address colours as ``the colour blending [was] not very intuitive". Figure~\ref{fig:cor_Qs}(a) visualises the associations between parent codes for this question and highlights some degree of positive association between codes reflecting decisions (D), optimisation (O), and the why or purpose (W) surrounding decisions ($\tau \sim 0.3$). Statistical concepts were also often noted with the why/purpose ($\tau \sim 0.3$), while location (L) was often associated positively with catchment knowledge (K) or decision-making concepts (D) ($\tau \sim 0.3$).  Cognition and usability (C) was slightly negatively associated with decision-making (D) ($\tau \sim -0.2$), along with map visuals (V) and the purpose of the decision-making (W) ($\tau \sim -0.3$),  possibly reflecting some confusion in how to make decisions.

Themes captured by the second question -- the logic used in ranking regions of the Upper Burdekin -- largely centred around statistical concepts (S: S1,S2) including uncertainty and associated summary statistics to characterise it, with some mentions around visuals (V: V1), particularly around colour, decision making (D: D1), catchment concepts (K: K3) and location (L) (Table~\ref{tab:content_summary}). These associations ($\tau$ ranged between 0.2 and 0.4) were also noted in Figure~\ref{fig:cor_Qs}(b), reflecting comments from participants that went into specific details about their logic e.g. ``High uncertainty first, ... higher volumes (less white) presuming that smaller values are easier to measure ... and need less monitoring", or they ``assumed increased variability around higher TSS" required ``higher sampling effort ... to reduce uncertainty". 

Only seven parent codes were mentioned in responses to the third question -- whether the logic of ordering changed from the first assessment to the last (Table~\ref{tab:content_summary}). Across all responses, 23 participants (59\%) indicated that their logic did not change or did not think it changed. Of the codes represented, three dominated the conversations: cognitive load and clarity (C: C2,C3), statistical concepts (S:S1,S2), and visuals (V: V1,V7), with some reference to decision-making (D: D1). Figure~\ref{fig:cor_Qs}(c), amplifies these themes, showing strong positive associations ($\tau$ ranged between 0.38 and 0.45).  Those who provided information``questioned whether [they] applied a consistent approach across each graph", indicated that the activity was a ``guessing game", or that while the``2 colours made the assessment easier", the ``multicolours provided nuance so [it] took longer to decide", therefore hinting at considerable cognitive load related to interpreting colours for decision-making and therefore potentially leading to a change in logic. Others were quite clear in their response, indicating that ``without the uncertainty rating, [they] just chose areas which had the highest TSS measured ... However, the uncertainty rating made it clear where the data was unreliable and more sampling would be needed".

The final question -- whether participants had any further comments or thoughts -- elicited responses of improvement and recommendations relating to colour schemes, needing feedback, suggestions of other measures of uncertainty that could be considered, in addition to suggestions for improvements relating to the survey itself.  Themes that were captured as a result were naturally around a participant's cognitive load and usability (C: C2,C6), statistical concepts (S: S1-S3) and visuals (V: V1,V8) (Table~\ref{tab:content_summary}), leading to very high associations shown in Figure~\ref{fig:cor_Qs}(d), which ranged between 0.2 to 0.73. Notably, one comment voiced concerns about visual impairments relating to the colour scheme used, suggesting alternative colour schemes and representations that could be offered. 

\section{Discussion}\label{sec:discussion}

This study presents a unique vantage point into the efficacy of uncertainty visualisations in the decision-making process of environmental experts.

The results point to the nuanced reality of real-world decision-making; there is no single lens on uncertainty. Decision-makers in real-world settings must operate in the grey, and they do not engage with uncertainty in a homogeneous way, even within industries or roles. The results of this study reinforce the conclusion that uncertainty visualisations do not have a uniform effect on decision-making, and provide insight into how to support decision-makers faced with nuanced decisions. The Bradley-Terry log-linear models showed that including uncertainty in the visualisation influenced participants' decisions, although the effect was not uniform. These models also indicated that perceived domain expertise was associated with differences in regional preferences.  However, the interaction between these two factors was not significant, suggesting that the effect of uncertainty on prioritisation was broadly consistent across participants, regardless of their level of GBR knowledge. Changed decisions occurred most often for those selections after the first ranked; participants seemed to have clarity about the highest priority region, but once it came to making subsequent prioritisation, decision-making was less clear, particularly if uncertainty was included on a map.  

Using the log-linear analysis results, the years with the most significant preferential differences relating to map type were 1992/1993 and 2005/2006.  When GBR familiarity was considered, additional differences emerged for 1999/2000 and 2002/2003. For many of the maps, the differences noted were in terms of the size of the worth estimates, with GBR familiarity showing larger differences between worth estimates, indicating quite clear separation between ranking preferences. In the case of 2005/2006, those participants who were familiar with the GBR prioritised region A for further sampling, followed by region D, while those not familiar showed some doubt in whether it was A or D. As highlighted in Kuhnert et al. \citeyear{Kuhnert2018}, sediment generation across the Upper Burdekin sub-catchment exhibits substantial spatial and temporal variability, with erosion patterns influenced by event timing, duration, and magnitude. Bainbridge et al. \citeyear{Bainbridge2014} identified tributary hot spots in the northern part of the catchment (region A), as well as erosion hot spots associated with the Clarke River (region C) and Basalt River (region D), noting that the Clarke River is the largest tributary draining into the Upper Burdekin River before it reaches the end-of-catchment site at Sellheim (region D).  Given these complex catchment dynamics, it is plausible that participants familiar with the GBR drew on contextual knowledge when interpreting and prioritising regions for further sampling.  However, the observed preferences should be interpreted cautiously, as participants were selecting from a limited set of map alternatives rather than making decisions in an operational management setting.

The content analysis results further support the argument that decision-making in the presence of uncertainty is inherently sociotechnical. In instances where the decision was not clear, respondents' self-reported decision-logic prioritised based on areas of expertise (e.g. statistical, visual) alongside social drivers including value judgements about high TSS being \emph{worse} than low TSS. Similarly high uncertainty in TSS, especially relative to estimated TSS, was often identified as \emph{bad}, with multiple individuals taking different approaches to incorporating this information into decisions.  This supports \cite{delacroix2025}'s call for sociotechnical approaches to defining and communicating uncertainty in ways that maintain human agency in decision-making. The lens through which different actors interpret, use, and make decisions around spatio-temporal visualisations with uncertainty is shaped by the interplay of technical information, prior knowledge, and social context.

Further, the content analysis highlights the diverse ways in which decision-makers engage with and respond to uncertainty. For a subset of participants, explicit statements or implicit suggestions indicate that using the bivariate maps containing uncertainty increased the cognitive demand of the decision-making process. This could indicate uneven, deeper engagement with the ranking task by some; equally, it may also suggest that the inclusion of additional information into the expert decision-making workflow must be justified and demonstrably valuable to users. Another subset of participants (which did not exclude those commenting on cognitive load) wanted even further information, on top of the provided uncertainty. This included those who requested additional hydrologic information, such as overall flows, as well as those who wanted more analytics-focused information, such as tables for the numbers that were driving the map visualisations. This finding shows that experts' engagement with uncertainty information is neither uniform nor prescriptive, being shaped by differing preferences and decision-making approaches.  

For both of the above subsets, it is important to note that there is no inherently 'right' way to engage with the additional uncertainty information as presented. Rather, there is value to the heterogeneous perspectives and comments. Given the expert nature of the participant cohort, these unique perspectives and experiences offer insight into decision-making processes. In practice, visualisations that include uncertainty may facilitate the surfacing and discussion of these heterogeneous perspectives, thereby contributing to more thoughtful decision-making processes.

Practical implications arising from this study are foremost that uncertainty information induces different cognitive processes and engagement with the modelled estimates relative to predictions alone. How decision-makers engage with uncertainty information is varied and expressed in a multitude of ways; while uncertainty may add complexity and cognitive load, its inclusion also triggered deeper engagement with concepts such as underlying data assumptions and visual creation processes. This strongly suggests that there is value in uncertainty being expressed alongside predictions, and expanding our understanding and inclusion of the different ways in which people engage with this information in making decisions, particularly amongst expert audiences.

Lastly, the pilot and main study collectively underscore the importance of visual design choices, particularly colour, in supporting decision-making with uncertainty information. The pilot allowed us to solicit and incorporate feedback to improve the final study. Interestingly, although the colour scheme was reviewed using the Coblis tool and updated in response to the pilot feedback, it was also mentioned by participants in the main study. The main study feedback about the colour schemes indicates the ongoing importance of thoughtful selection of colours in future studies. Where uncertainty is conveyed in a complex (geospatial) context, simplifying colours and reinforcing and repeating key information (eg. regions considered) as much as possible improves ability of users to engage with material more quickly.   

This study has a few limitations of note. First, this study has been conducted on a relatively small sample size on a specific environmental case study (sediments in the GBR) and does not reflect the opinions of the entire environmental decision-making community, nor all environmental contexts. It also relied on snowball recruitment, a method that while effective for reaching a dispersed professional population, is known to produce samples of limited diversity since seeds are drawn from the research team's prior contacts and subsequent referrals \citep{kirchherr2018snowball}. We sought to mitigate this by sharing the link with the public on LinkedIn and by recruiting a broad cross-section of technical and GBR experts across the co-author team. 
Further, while simulating a realistic scenario, the decisions made in this study are hypothetical and do not have real-world impact. They instead have highlighted the cognitive process people go through when navigating such complexity. This study was also limited by the form in which surveys were allowed to be distributed through our ethics and privacy process.  Considering more flexible survey instruments like reVISit \cite{cutler2026} could facilitate a more comprehensive randomised sampling design that allows participants to be assigned to different map orderings.  Despite these limitations, this study provides a unique perspective on expert decision-making using uncertainty. Future work should build on this by exploring additional uncertainty representations using tools like reVISit \cite{cutler2026} and assessing expert judgement mediated by uncertainty representations across larger and more diverse groups and in varied domains.   

\section{Conclusion}
\label{sec:conclusion}

In an era where foundation models and generative AI are increasingly being incorporated into research and end-user interfaces, this study's findings highlight the importance of carefully visualising and communicating uncertainty and understanding how it influences expert decision-making.  Uncertainty is not merely a technical characteristic of a model output. It is interpreted and acted upon by decision-makers whose judgements are shaped by their expertise, context, values, and objectives. As such, uncertainty communication should not be treated as an afterthought, but considered a core component of the modelling activity. Effective decision support requires the integration of statistical rigour with domain expertise, recognising that uncertainty is fundamentally a sociotechnical construct that emerges through the interaction between model outputs, visual representations and human interpretation.

\section{Conflicts of interest}
The authors declare that they have no competing interests.

\section{Funding}
This work is supported and funded by CSIRO.

\section{Data availability}

The data underlying this study consist of human participant survey responses collected under ethics approval from CSIRO's Social Science Human Research Ethics Committee. The dataset includes both quantitative ranking responses and qualitative free-text responses. To protect participant privacy and minimise the risk of re-identification, qualitative responses are not publicly available. De-identified quantitative data and analysis code may be made available by the corresponding author upon reasonable request, subject to applicable ethics, privacy, and institutional requirements.

\section{Code availability}

Code is available from the following GitHub repository: https://github.com/broldfield/user-study.

\section{Ethics}\label{sec:ethics}
This research received ethics approval from the CSIRO Social Science Human Research Ethics Committee (CSSHREC Approval No. H-214/24). The study was conducted in accordance with the National Statement on Ethical Conduct in Human Research (2023). All participants provided informed consent before commencing the survey and received a participant information sheet outlining the purpose of the study, the expected time commitment, data handling procedures, potential risks and benefits, and their rights as participants. Participation was voluntary, and participants could withdraw from the study at any time prior to submission of their responses. Participants were not compensated for their participation.

\section{Author contributions statement}

The Contributor Role Taxonomy (CRediT) was used to establish authorship as follows:
C.H., L.H. S.K., and B.O. conceived the experiment; P.K., C.H, S.K., B.O and S.H. designed the study; P.K., C.H., S.K. analysed the results; P.K., and S.H. wrote the original draft and reviewed the manuscript; S.H, , C.H., and L.H. reviewed and edited; P.K., B.O. and S.K. prepared visualisations.

\section{Acknowledgments}
The authors thank the colleagues and friends who reviewed the pilot study and provided feedback on how to improve the clarity of the images included and the overall study goals.

\bibliographystyle{unsrtnat}
\bibliography{references}

\newpage

\begin{appendices}

\section{Survey Instrument}\label{app:survey}

The survey was administered using Microsoft Forms and consisted of: participant consent, demographic information, tutorial exercises and map-ranking tasks, and text-based reflective questions. 

\subsection{Consent}

Participants were presented with a privacy statement and asked to indicate whether they consented to participate in the study. Participants who did not consent were instructed to discontinue the survey.

\subsection{Demographic Questions}

\begin{enumerate}
    \item \textbf{Age group}
    \begin{itemize}
        \item 18--24
        \item 25--34
        \item 35--44
        \item 45--54
        \item 55--64
        \item 65+
    \end{itemize}

    \item \textbf{Gender identity}
    \begin{itemize}
        \item Man
        \item Woman
        \item Non-binary
        \item Prefer not to say
        \item Other (free text)
    \end{itemize}

    \item \textbf{Highest level of education completed}
    \begin{itemize}
        \item High School
        \item TAFE Degree
        \item Bachelor Degree
        \item Graduate Degree
        \item Other (free text)
    \end{itemize}

    \item \textbf{What is your primary occupation?}

    Free text response.

    \item \textbf{What is the primary industry you work in?}
    \begin{itemize}
        \item Consulting / Industry
        \item Academia / Research
        \item Government (Non-Research)
        \item Government (Research)
        \item Non-profit
        \item None of the above
        \item Other (free text)
    \end{itemize}

    \item \textbf{Are you familiar with the Great Barrier Reef catchments?}
    \begin{itemize}
        \item Yes
        \item No
    \end{itemize}
\end{enumerate}

\subsection{Tutorial Exercises}

Prior to the decision-making task, participants completed three tutorials designed to familiarise them with the visualisations used throughout the study.

\subsubsection{Tutorial A: Understanding the Bivariate Legend}

\begin{wrapfigure}[10]{r}{0.3\textwidth} 
    \vspace{-20pt}
    \centering
    \includegraphics[width=0.2\textwidth]{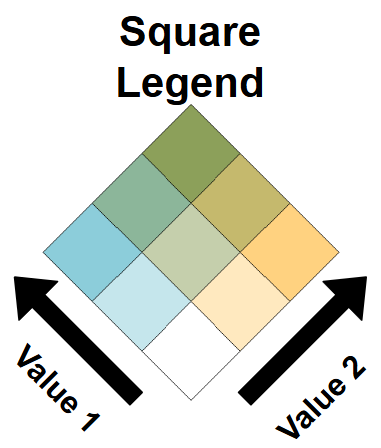}
\end{wrapfigure}

Participants were introduced to the colour scheme used in the study as follows: 

In this study you will be presented several maps that use colour to convey information.

Firstly, square and rectangle shaped legends are used to show what each colour means. Rectangle legends are used when there is only one value, and square legends are used when there are two values.

The attached image shows a Square Legend. On the left, the colour goes from White to Blue as Value 1 increases. On the right, the colour goes from White to Yellow as Value 2 increases. When both Value 1 and Value 2 increase, a mix of Blue and Yellow is used therefore the colour becomes greener. 

\subsubsection{Tutorial B: Ice Cream Example}

\begin{wrapfigure}[12]{r}{0.4\textwidth} 
    \centering
    \includegraphics[width=0.4\textwidth]{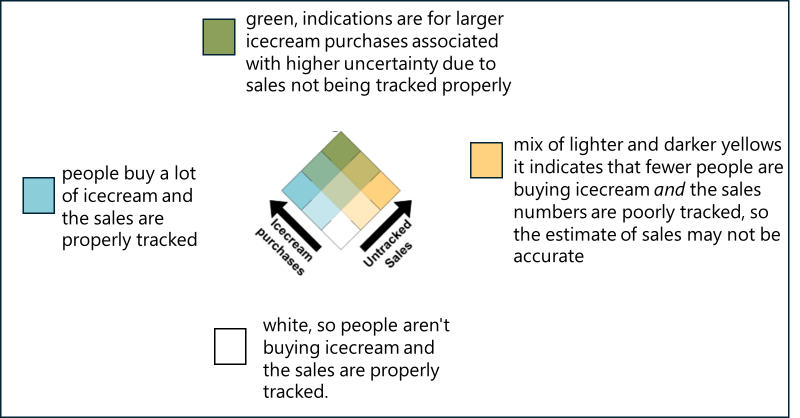}
\end{wrapfigure}

Participants were presented with an illustrative example:

In this short tutorial, we have a Legend with values applied to it. This legend will be used in the next tutorial section.  For this example, Value 1 is icecream purchases, how many people buy icecream when doing their groceries. Value 2 is untracked sales, which is an indicator of variability in our confidence in these figures, where error could be introduced due to factors like lack of sales tracking; lack of calibration or other errors in their tracking systems so sales aren't correctly counted.  

In the next tutorial, a sample map will be shown with regions that are coloured in using this legend.

\subsubsection{Tutorial C: Practice Map}

\begin{wrapfigure}{r}{0.4\textwidth} 
    \centering
    \includegraphics[width=0.4\textwidth]{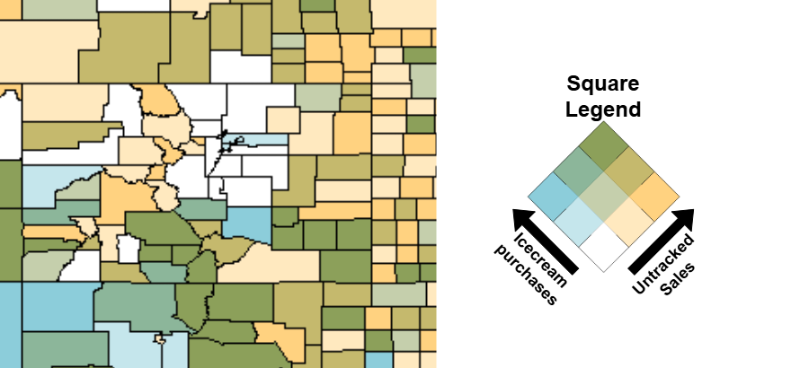}
\end{wrapfigure}

Participants viewed a sample map and corresponding legend and answered the following question:

Here we have a sample map, with the legend from the previous tutorial on the right. The map contains regions that correspond to the legend.
Answer the question below to complete the tutorial and continue to the study.

\begin{quote}
Which side of the map roughly has more untracked sales?
    \begin{itemize}
        \item Left side of map
        \item Right side of map
    \end{itemize}
\end{quote}

\subsection{Upper Burdekin Decision-Making Task}

\begin{wrapfigure}{r}{0.3\textwidth}
    \vspace{-60pt}
    \centering
    \includegraphics[width=0.3\textwidth]{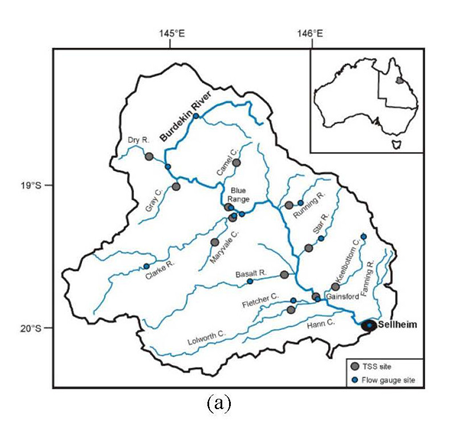}
\end{wrapfigure}

Participants were introduced to the Upper Burdekin catchment case study and provided background information regarding:

The case study we are exploring for this user study is Total Suspended Sediments (TSS) in the Upper Burdekin Catchment, a sub-catchment of the Burdekin basin (~36,000 km2), located within the Great Barrier Reef (GBR) catchment area, in Queensland, Australia.  This area is known to be contributing higher TSS than any other catchment area in the GBR.  High TSS is associated with reduced photosynthesis and reduced growth of corals and seagrasses, as well as higher macroalgae. So a primary focus is the management of TSS upstream within the catchments.

The map of the Upper Burdekin shown above, highlights rivers and streams feeding into the downward Sellheim site, with water flowing from north to south. The main river within this catchment is the Burdekin River, with smaller rivers feeding off it.  The grey circles on this map indicate sites where TSS has been measured, while the blue circles indicate sites where flow gauges exist. Over the years, extreme flooding has occurred, which can alter the flow rate within the catchment. When the flow rate increases, it often leads to higher levels of TSS because faster-moving water can carry more particles, particularly in areas of erosion. Conversely, a lower flow rate typically results in reduced TSS as the water's capacity to transport particles diminishes. The TSS concentration naturally varies throughout a catchment based on factors such as varying flow rates in different rivers and streams and the mixing of upstream sources that have varying TSS concentrations.

\textbf {Your Task:}

In the following sections, you will be shown a compilation of 10 maps of the Upper Burdekin Catchment that correspond to a particular year where TSS has been estimated.  Each map will represent a different year and will appear in no particular order.  Maps will either:

\begin{enumerate}
    \item show TSS (mg/L) only, as a graduated colour based on a 3x1 rectangular legend (white indicates low TSS, pink indicates high TSS) for each spatial subregion within the Upper Burdekin; or
    \item show TSS and its associated uncertainty as a 3x3 square legend (similar to Tutorial 3) that allows you to visualise the TSS estimate with its uncertainty for each spatial subregion.
\end{enumerate}

You will be asked to make funding decisions for five regions (A-E) highlighted with thick black borders on each map. Use the interactive cards to rank the regions from highest to lowest priority for funding by dragging the cards. There are no right or wrong answers.

\subsection{Maps}
Participants were shown ten maps displaying modelled TSS information for different years, as provided in Figures \ref{fig:tss_uncertainty1} and \ref{fig:tss_uncertainty2}. For each map, participants answered the following question:
\begin{quote}
Which region in the Upper Burdekin catchment would you place more sampling effort?
\end{quote}

Participants ranked the regions A-E from highest to lowest priority for future sampling investment.

\subsection{Open-ended Questions}

\begin{enumerate}
    \item \textbf{Was it useful to have uncertainty information when making decisions about where to sample?}

    Response options: Not at all useful, Slightly useful, Somewhat useful, Moderately useful, Extremely useful

    \item \textbf{Why or why not? Please explain your answer.}

    Free text response.

    \item \textbf{What logic did you use for each type of graph to determine the ordering?}

    Free text response.

    \item \textbf{Did the logic of your ordering change from your first assessment to your last? If so, how?}

    Free text response.

    \item \textbf{Any further comments or thoughts about this survey experience?}

    Free text response.
\end{enumerate}

\subsection{End of Study}

Participants were thanked for their participation and informed that responses would be analysed anonymously and used to inform future research.


\section{Content Analysis Codebook}\label{app1}

\begin{table}[htpb]
\caption{Coding scheme outlining the code ID, parent theme, code and definition used in the content analysis} \label{tab:coding-scheme}
\begin{tabularx}{\textwidth}{c|l|>{\raggedright\arraybackslash}X|>{\raggedright\arraybackslash}X}
\toprule
\textbf{CodeID} & \textbf{Parent} & \textbf{Code} & \textbf{Definition} \\ \hline

C1 & Concept \& Usability & Decision Relevance & Uncertainty helps with decision-making. \\ 
C2 & Concept \& Usability & Complexity \& Cognitive Load  & Complexity of information. \\
C3 & Concept \& Usability & Change in logic, influenced,  &   \\
   &                      & or learned behaviour. & Did you change your logic as \\
   &                      &                      & you moved through questions? \\
C4 & Concept \& Usability & Misinterpretation & Not understanding uncertainty \\
   &                      &                   & e.g. "white colour" as NA. \\
C5 & Concept \& Usability & Feedback & Users wanting feedback about  \\
   &                      &          & correctness of usage. \\
C6 & Concept \& Usability & Layout style and colour schemes & Suggestions of how to improve \\ \hline
L1 & Location & Spatial representation where & Examples: low, upper, north,  \\
   &          & uncertainty could be interpreted  & area, regions etc.\\ \hline
F1 & Other Factors & Factors or variables that &  Users used other factors  \\
   &                & varied due to uncertainty & to explain usefulness. \\ \hline
K1 & Catchment Concepts & Knowledge of the GBR &  Understood GBR issues.\\
K2 & Catchment Concepts & Flow & Discussed flow.\\
K3 & Catchment Concepts & TSS/concentration & Discussed TSS\\
K4 & Catchment Concepts & Catchment terminology & Evidence of catchment terminology\\ \hline
S1 & Statistical Concepts & Summary statistics & Examples: counts, range, density,\\
    &                      &                   &  predictions, percentage, proportion  \\
S2 & Statistical Concepts & Uncertainty & Mention of uncertainty, error, precision \\
S3 & Statistical Concepts & Sampling/measuring & Mention of sampling and/or measuring \\
S4 & Statistical Concepts & Complex Statistical Concepts & Examples:  Bayesian, AI, autocorrelation \\
S5 & Statistical Concepts & Expected Information & Information gain or utility \\
S6 & Statistical Concepts & Hypothesis testing & Comparing/hypothesis testing \\ \hline
V1 & Visuals/Map & Colour & Specific colour, or range. \\
V2 & Visuals/Map & Shape & Examples: polygon, square. \\
V3 & Visuals/Map & Map & map, graph \\
V4 & Visuals/Map & Legend & legend \\
V5 & Visuals/Map & Scale & Examples: scale \\
V6 & Visuals/Map & Blending & Examples: blending, mixing \\
V7 & Visuals/Map & Visual & Visuals (generally) \\
V8 & Visuals/Map & Impairments & Colour blindness, lack of visual affinity \\
V9 & Visuals/Map & Text & text \\
V10 & Visuals/Map & Resizing/dynamic & Examples: resizing graphs, dynamic \\ \hline
D1 & Decision & Where to place more effort & Where to sample or prioritise effort \\
D2 & Decision & More information needed for a decision &  fine-grained or actual numerics needed \\ \hline
W1 & Why/Purpose & Decision/choice of region & Choice of region \\
W2 & Why/Purpose & Risk & Identify risk \\
W3 & Why/Purpose & Funding & Funding \\ \hline
O1 & Optimisation & Optimisation & General Optimisation \\
O2 & Optimisation & Experimental design & Optimise through experimental design \\
O3 & Optimisation & Threshold & Optimise for a threshold \\
\bottomrule
\end{tabularx}
\end{table}

\end{appendices}

\end{document}